\documentclass[11pt, a4paper]{article}

\usepackage[a4paper, margin=2.5cm]{geometry}
\usepackage[utf8]{inputenc}
\usepackage[T1]{fontenc}
\usepackage[english]{babel}
\usepackage{lmodern}
\usepackage{microtype}

\usepackage{amsmath, amssymb}
\usepackage{booktabs}
\usepackage{graphicx}
\usepackage{hyperref}

\hypersetup{
    colorlinks=true,
    linkcolor=blue,
    citecolor=blue,
    urlcolor=blue
}



\title{\textbf{An Adaptive Finite Volume Method for Explicitly Resolved Multiphysics Transport in Heterogeneous Media}}

\author{
  David Trebotich\thanks{Corresponding author. E-mail: \texttt{dptrebotich@lbl.gov}} \quad\\
  \small Applied Mathematics and Computational Research Division, \\
  \small Lawrence Berkeley National Laboratory, 1 Cyclotron Road, Berkeley, CA 94720, USA
}

\date{December 2026}

\begin{document}

\maketitle

\begin{abstract}
We present a conservative, second-order accurate, adaptive finite volume algorithm for scalar advection-diffusion-reaction (ADR) transport coupled with two- and three-dimensional incompressible flow in complex heterogeneous media. This work extends the embedded boundary adaptive mesh refinement (\texttt{EBAMRINS}) framework originally presented by Trebotich and Graves (\emph{Commun.\ Appl.\ Math.\ Comput.\ Sci.}, 10(1):43--82, 2015) for incompressible Navier--Stokes in complex geometries and the single-phase incompressible Navier--Stokes formulation of Miller and Trebotich (\emph{J.\ Comput.\ Phys.}, 564:115102, 2026) for sharp-interface representation of multiphase flow. The present work isolates and develops the transport component using a Cartesian grid embedded boundary (cut-cell) discretization in which irregular control volumes are formed by intersecting solid boundaries with a structured rectangular mesh and reduce cleanly to standard finite difference approximations in regular interior cells. The coupled transport and flow equations are advanced via a semi-implicit predictor-corrector projection formulation, with second-order Godunov-type upwinding on a discretely divergence-free marker-and-cell (MAC) advective velocity. The small-cell stability problem associated with cut-cell methods is avoided through a volume-weighted formulation that is consistent with elliptic solvers resulting from Crank--Nicolson parabolic discretizations, while a conservative cut-cell scalar redistribution scheme favorably cancels the neighbor volume fraction analytically from the update denominator to guarantee strict $L^\infty$-norm preservation ($c \in [0,1]$). Block-structured adaptive mesh refinement (AMR) and GPU-accelerated algebraic multigrid (EB-AMG) via a Chombo-PETSc-hypre software interface enable resolved multiscale simulations from pore- to device- and engineering scales. The method is verified for second-order convergence in $L_1$, $L_2$, and $L_\infty$ norms and demonstrated on 2D and 3D reactive transport benchmarks in packed porous media.
\end{abstract}

\noindent\textbf{Keywords:} advection-diffusion-reaction; incompressible Navier--Stokes; embedded boundary method; cut-cell finite volume method; scalar redistribution; porous media reactive transport; adaptive mesh refinement.

\section{Introduction}

Many important fluid dynamics and energy applications rely on explicit resolution of coupled fluid flow and reactive scalar transport in complex heterogeneous geometries at microscale and even nanoscale resolutions. In geologic subsurface porous and fractured media, microscale direct numerical simulations (DNS) are increasingly used to investigate pore-scale reactive transport processes and their controls on effective geochemical reaction rates \cite{molinsETAL:2012, molinsETAL:2014, CiSE2014, molins2017mineralogical, molins2019multiscale, molins2021simulation, KneafseyTrebotichLigocki:2023, MolinsTrebotich:2023, molins2024approaches}. Because subsurface systems are traditionally modeled at macroscopic continuum scales using effective medium approximations over a Representative Elementary Volume (REV) \cite{Bear:1988}, emergent microscale dynamics---such as incomplete pore-throat mixing, local Reynolds and P\'eclet number channeling, and mineral precipitation or dissolution that alters pore-space topology \cite{TrebotichETAL:2024}---are lost in continuum formulations. Moreover, laboratory-derived macroscopic reaction rate parameterizations frequently exhibit orders-of-magnitude discrepancies relative to field observations \cite{white2003effect}, necessitating pore-scale models that explicitly resolve fluid-mineral interfaces across tortuous, multiply-connected pore networks to establish rigorous upscaling laws. A similar case can be made for thermal transport in geothermal systems where explicit resolution of stimulated fracture surface area in the presence of hot rock is needed to accurately quantify heat capacity in these subsurface systems. Beyond subsurface science, resolved coupled flow and advection-diffusion-reaction (ADR) transport in confined heterogeneous geometries is critical at engineering device scales, including nanoscale topology of high heat flux materials for industrial cooling, concentration polarization and membrane fouling across feed spacers in reverse osmosis desalination systems \cite{VanWagnerETAL:2009,Trebotich:2024} and coupled transport in porous manufacturing media \cite{TrebotichLigocki:2023}.

Cartesian grid embedded boundary (or cut-cell) methods provide an attractive mathematical and computational foundation for solving partial differential equations (PDEs) in arbitrarily complex geometries \cite{Pember-etal:1995,Johansen-Colella:1998,McCorquodale-Colella-Johansen:2001,Colella-Graves-Keen-Modiano:2006}, complementing alternative Cartesian approaches such as immersed boundary \cite{Peskin1972,LaiPeskin:2000}, immersed interface \cite{LeVeque-Li:1994,Li-Ito:2006}, ghost fluid \cite{FedkiwETAL:1999,Egan-Gibou:2020}, and unfitted finite element or discontinuous Galerkin methods \cite{BUrman-Claus-Hansbo-Larson-Massing:2015,Saye-Part1:2017,Badia-Martin-Neiva-Verdugo:2021}. In the embedded boundary finite volume approach, irregular control volumes are formed directly by intersecting solid boundaries with a structured rectangular mesh, and conservative discretizations are constructed via discrete integration of the divergence theorem with fluxes evaluated at face and boundary centroids. A principal advantage of this formulation is automated, high-accuracy grid generation directly from constructive solid geometry (CSG), CAD surface tessellations, or raw X-ray microtomography and FIB-SEM imagery \cite{AftosmisMeltonBerger,Ligocki-Schwartz-Percelay-Colella:2008,SchwartzETAL:2015}. Furthermore, Cartesian cut-cell grids combine naturally with block-structured adaptive mesh refinement (AMR) \cite{bergerOliger:1984,bergerColella:1989,MARTIN2000271,MARTIN20081863} to focus fine spatial resolution dynamically around sharp reactive fronts and boundary layers while leaving quiescent regions at coarser resolution.

Applying explicit and semi-implicit cut-cell methods to coupled incompressible flow and scalar transport requires overcoming two fundamental numerical challenges: (i) the ``small-cell stability problem,'' in which arbitrarily small cut-cell volume fractions $\kappa \ll 1$ impose prohibitive explicit CFL timestep restrictions or destabilize boundary gradients \cite{Ye1999,Popinet2003,Kirkpatrick2003,Chung2006,SciDAC2008,OvertonKatzETAL:2023}, and (ii) strict preservation of physical $L^\infty$ bounds (positivity and monotonicity, e.g., $c \in [0,1]$) for transported scalar concentrations in irregular cut cells, which is essential to prevent unphysical negative concentrations from destabilizing stiff geochemical reaction networks \cite{molinsETAL:2012,CiSE2014}. In Trebotich and Graves \cite{Trebotich-Graves:2015}, an adaptive finite volume predictor-corrector projection method (implemented in the Chombo-based \texttt{EBAMRINS} framework) was established for the incompressible Navier--Stokes equations, introducing a volume-weighted formulation that avoids the small-cell problem altogether by matching volume-weighted advective source terms directly to the finite volume elliptic operator structure $\kappa \mathcal{L}\varphi = \kappa f$. Related single-phase incompressible Navier--Stokes treatments and cut-cell projection refinements also appear within the sharp-interface multiphase formulation of Miller and Trebotich \cite{Miller-Trebotich:2026}, alongside GPU-accelerated exascale heterogeneous CFD scaling on OLCF Frontier \cite{Trebotich:2024} reaching over $4.12 \times 10^{11}$ degrees of freedom in replicated sphere-packed cylinders exceeding $20~\text{m}$ in length at $19.5~\mu\text{m}$ resolution---surpassing conventional continuum REV limits---and extensions to moving sharp-interface multiphase flows \cite{Miller-Trebotich:2012,Miller-Trebotich:2026}.

This paper formally separates and extends the scalar ADR transport capability that originated as part of the \texttt{EBAMRINS} effort into a standalone adaptive embedded boundary finite volume algorithm for reactive scalar transport in complex 2D and 3D heterogeneous media. It is this conservative transport capability with explicit resolution of the surface area of fluid-solid interfaces that supports the family of codes known as Chombo-Crunch. Building directly on the single-phase flow foundations in \cite{Trebotich-Graves:2015} and \cite{Miller-Trebotich:2026}, we detail the volume-weighted Crank--Nicolson scalar discretization, introduce a conservative mass-weighted cut-cell scalar redistribution scheme with analytical $\kappa$-cancellation for strict $L^\infty$-norm preservation ($c \in [0,1]$), verify second-order convergence in $L_1$, $L_2$, and $L_\infty$ norms, and demonstrate dynamic AMR front tracking and 3D reactive heterogeneous transport across packed porous media.

\section{Governing Equations}
\label{sec::governing}

We consider the incompressible Navier--Stokes equations with constant density coupled to an advection-diffusion-reaction (ADR) equation for a transported scalar concentration (or density) $c(\mathbf{x},t)$ on an irregular fluid domain $\Omega \subset \mathbb{R}^D$ ($D = 2, 3$):
\begin{align}
  \frac{\partial \mathbf{u}}{\partial t} + (\mathbf{u} \cdot \nabla) \mathbf{u} &= -\nabla p + \nu \Delta \mathbf{u}, \label{eq:NS} \\
  \nabla \cdot \mathbf{u} &= 0, \label{eq:incompressibility} \\
  \frac{\partial c}{\partial t} + (\mathbf{u} \cdot \nabla) c &= \nabla \cdot (\mathcal{D} \nabla c) + R(c), \label{eq:ADR}
\end{align}
where $\mathbf{u}$ is the fluid velocity, $\nabla p$ is the kinematic pressure gradient, $\nu$ is the kinematic viscosity, $\mathcal{D}$ is the molecular diffusivity of the scalar species, and $R(c)$ is a volumetric reaction source or sink term (generalizing directly to multi-component reactive species vectors $\mathbf{c} = (c_1, \dots, c_M)^T$ \cite{molinsETAL:2012,CiSE2014}). Because the velocity field is divergence-free (\ref{eq:incompressibility}), the convective derivatives take the equivalent conservative flux-divergence forms $(\mathbf{u}\cdot\nabla)\mathbf{u} = \nabla \cdot (\mathbf{u}\mathbf{u})$ and $(\mathbf{u}\cdot\nabla)c = \nabla \cdot (c \mathbf{u})$.

To close the initial boundary value problem (IBVP) given initial data $\mathbf{u}^0 = \mathbf{u}(\mathbf{x},0)$, $p^0 = p(\mathbf{x},0)$, and $c^0 = c(\mathbf{x},0)$, we prescribe boundary conditions on the domain and embedded solid boundaries $\partial \Omega$. For pressure- or inflow-driven flow along the $x$-direction in a channel of half-width $a$, representative boundary conditions are:
\begin{align}
  \text{Inflow:} \quad & \mathbf{u} = \left(\frac{3}{2}\bar{u}(1 - y^2/a^2), 0\right), \quad \frac{\partial p}{\partial x} = 0, \quad c = \bar{c}, \label{eq:inflow} \\
  \text{Solid walls / EB:} \quad & \mathbf{u} = \mathbf{0}, \quad \mathbf{n} \cdot \nabla p = 0, \quad \mathbf{n} \cdot \nabla c = 0 \quad (\text{or } -\mathcal{D}\mathbf{n}\cdot\nabla c = R_s(c)), \label{eq:walls} \\
  \text{Outflow:} \quad & \frac{\partial \mathbf{u}}{\partial x} = \mathbf{0}, \quad p = 0, \quad \frac{\partial c}{\partial x} = 0, \label{eq:outflow}
\end{align}
where $\bar{u}$ is the mean inflow velocity, $\bar{c}$ is the injected scalar concentration, $\mathbf{n}$ is the outward unit normal on $\partial \Omega$, and $R_s(c)$ denotes an optional mineral surface reaction flux on reactive embedded boundaries \cite{molinsETAL:2012,molinsETAL:2014}.

\section{Algorithm Discretization on Regular Grids}
\label{sec::FDM}

In regular Cartesian cells away from embedded boundaries, the finite volume discretization reduces to a cell-centered finite difference predictor-corrector formulation based on Bell, Colella, and Glaz \cite{BCG} and Trebotich, Colella, and Graves \cite{trebColella:2001,Trebotich-Graves:2015}. Let $U^n$ and $c^n$ denote discrete cell-centered approximations to velocity and scalar concentration at time $t^n = t^{n-1} + \Delta t$ on a uniform mesh of spacing $h$, and let $\nabla p^{n-1/2}$ denote the lagged time-centered pressure gradient. A second-order temporal discretization of (\ref{eq:NS}) and (\ref{eq:ADR}) takes the form
\begin{align}
  U^{n+1} &= U^n + \Delta t \left( \nu \Delta U^{n+1/2} - [(U \cdot \nabla) U]^{n+1/2} - \nabla p^{n+1/2} \right), \\
  c^{n+1} &= c^n + \Delta t \left( \nabla \cdot (\mathcal{D} \nabla c)^{n+1/2} - [\nabla \cdot (c U)]^{n+1/2} + R^{n+1/2} \right),
\end{align}
combining second-order Godunov upwinding for hyperbolic transport, Crank--Nicolson implicit integration for viscous and diffusive terms, and Hodge projections to enforce incompressibility.

\subsection{Temporal Discretization and Approximate Projection}

Writing both the momentum equation (\ref{eq:NS}) and the scalar ADR equation (\ref{eq:ADR}) in parabolic form $q_t = \mathcal{L}(q) + f(q)$, we advance the diffusive and viscous operators via the second-order Crank--Nicolson scheme. Although earlier cut-cell heat equation studies recommended two-stage $L_0$-stable Runge--Kutta schemes (TGA) \cite{TGA,McCorquodale-Colella-Johansen:2001} over Crank--Nicolson, we have observed complete stability with Crank--Nicolson across stationary and moving embedded boundaries \cite{Miller-Trebotich:2012,Trebotich-Graves:2015,Miller-Trebotich:2026} while cutting the number of Helmholtz elliptic solves per timestep in half (requiring only $D$ velocity and $1$ scalar Helmholtz solve per step rather than $2D + 2$).

For momentum, the Crank--Nicolson predictor computes an intermediate velocity $U^{n+1,*}$ satisfying no-slip boundary conditions:
\begin{align}
  \left( I - \frac{\nu \Delta t}{2} \Delta \right) U^{n+1,*} &= \left( I + \frac{\nu \Delta t}{2} \Delta \right) U^n + \Delta t \, \mathbf{f}^{n+1/2}, \label{eq:CN_mom} \\
  \mathbf{f}^{n+1/2} &= -\nabla \cdot (U U)^{n+1/2} - \nabla p^{n-1/2}. \label{eq:CN_mom_rhs}
\end{align}
Similarly, the scalar concentration is advanced to $t^{n+1}$ via
\begin{align}
  \left( I - \frac{\Delta t}{2} \nabla \cdot \mathcal{D} \nabla \right) c^{n+1} &= \left( I + \frac{\Delta t}{2} \nabla \cdot \mathcal{D} \nabla \right) c^n + \Delta t \, g^{n+1/2}, \label{eq:CN_scalar} \\
  g^{n+1/2} &= -\nabla \cdot (c U)^{n+1/2} + R^{n+1/2}. \label{eq:CN_scalar_rhs}
\end{align}

To enforce $\nabla \cdot U^{n+1} = 0$, we apply a cell-centered approximate Hodge projection \cite{Chorin:1068,Almgren-Bell-Crutchfield:2000,MARTIN2000271,Trebotich-Graves:2015} to $W = U^{n+1,*} + \Delta t \nabla p^{n-1/2}$:
\begin{equation}
  \mathbf{L} \phi = \mathbf{D}(W), \qquad U^{n+1} = W - \mathbf{G}(\phi), \qquad \nabla p^{n+1/2} = \frac{1}{\Delta t}\mathbf{G}(\phi), \label{eq:CC_proj}
\end{equation}
where $\mathbf{D}$ is the conservative face-to-cell divergence, $\mathbf{G}^{\text{mac}}$ is the exact face-centered normal finite difference gradient, $\mathbf{L} \equiv \mathbf{D}\mathbf{G}^{\text{mac}}$ is the standard discrete Laplacian, and the cell-centered projection $\mathbf{P} = \mathbf{I} - A^{F\rightarrow C}(\mathbf{G}^{\text{mac}} \mathbf{L}^{-1} \mathbf{D} A^{C\rightarrow F})$ wraps cell-to-face ($A^{C\rightarrow F}$) and face-to-cell ($A^{F\rightarrow C}$) averaging operators around the exact marker-and-cell (MAC) projection $\mathbf{P}^{\text{mac}} = \mathbf{I} - \mathbf{G}^{\text{mac}}\mathbf{L}^{-1}\mathbf{D}$. Complete boundary extrapolation stencils and coarse-fine interface matching conditions for $\mathbf{P}$ and $\mathbf{P}^{\text{mac}}$ are given in \cite{Trebotich-Graves:2015}. As established in \cite{PNAS,trebColella:2001,Trebotich-Graves:2015}, a single projection yields $\mathbf{D}(U^{n+1}) = \mathcal{O}(h^2)$ with a second-order scalar pressure and first-order pressure gradient; if a second-order pressure gradient is desired, one additional projection initialized from the first pressure iterate recovers second-order convergence in $\nabla p$ at negligible cost.

\subsection{Hyperbolic Discretization for Velocity and Reactive Scalars}
\label{sec::hyperbolic}

Both the momentum convective derivative $\nabla \cdot (UU)^{n+1/2}$ and the scalar convective derivative $\nabla \cdot (cU)^{n+1/2}$ are discretized in conservative flux form using a second-order unsplit Godunov upwind predictor \cite{BCG,Colella-Graves-Keen-Modiano:2006,almgrenETAL:1998}. In 2D ($U=(u,v)$, indices $(i,j)$, mesh spacing $\Delta x = \Delta y = h$), upstream-centered Taylor expansion in space and time to cell faces at $t^{n+1/2}$ yields left/right ($+$ / $-$) edge states for $q \in \{U, c\}$:
\begin{align}
  \hat{q}_{i,j}^{x,\pm} &= q_{i,j}^n \pm \frac{1}{2} \min\left[ \left(1 \mp u_{i,j}^n \frac{\Delta t}{h}\right), 1 \right] (\delta_x^N q)_{i,j}^n - \frac{\Delta t}{2h} v_{i,j}^n (\delta_y^T q)_{i,j}^n + \frac{\Delta t}{2} S_q(q_{i,j}^n), \\
  \hat{q}_{i,j}^{y,\pm} &= q_{i,j}^n \pm \frac{1}{2} \min\left[ \left(1 \mp v_{i,j}^n \frac{\Delta t}{h}\right), 1 \right] (\delta_y^N q)_{i,j}^n - \frac{\Delta t}{2h} u_{i,j}^n (\delta_x^T q)_{i,j}^n + \frac{\Delta t}{2} S_q(q_{i,j}^n),
\end{align}
where the explicit parabolic/reaction predictor source is $S_U(U^n) = \nu \Delta U^n$ for velocity (omitting $\nabla p$, which is recovered via the MAC projection) and $S_c(c^n) = \nabla \cdot (\mathcal{D}\nabla c^n) + R(c^n)$ for the scalar. Normal slopes $(\delta_d^N q)_{i,j}^n$ employ the second-order monotonized van Leer limiter \cite{VanLeer:1979}:
\begin{equation}
  (\delta_x^N q)_{i,j}^n =
  \begin{cases}
    \operatorname{sign}(q_{i+1,j}^n - q_{i-1,j}^n) \min\bigl( 2|q_{i,j}^n - q_{i-1,j}^n|, \\
    \quad 2|q_{i+1,j}^n - q_{i,j}^n|, \, \frac{1}{2}|q_{i+1,j}^n - q_{i-1,j}^n| \bigr), & (q_{i+1,j}^n - q_{i,j}^n)(q_{i,j}^n - q_{i-1,j}^n) > 0, \\
    0, & \text{otherwise},
  \end{cases}
\end{equation}
while upwinded transverse slopes incorporate the Minion viscous/diffusive stability correction \cite{Minion}:
\begin{equation}
  (\delta_y^T q)_{i,j}^n =
  \begin{cases}
    q_{i,j+1}^n - q_{i,j}^n + \frac{\Delta t}{2}\left( S_q(q_{i,j+1}^n) - S_q(q_{i,j}^n) \right), & v_{i,j}^n < 0, \\
    q_{i,j}^n - q_{i,j-1}^n + \frac{\Delta t}{2}\left( S_q(q_{i,j}^n) - S_q(q_{i,j-1}^n) \right), & v_{i,j}^n \ge 0,
  \end{cases}
\end{equation}
with analogous expressions in $x$ (and $z$ in 3D). One-sided differences are used at domain boundaries, and linear interpolation with flux registers is applied at AMR coarse-fine interfaces \cite{almgrenETAL:1998,MARTIN20081863}.

First, solving the velocity Riemann problem at faces produces $\bar{U}$, which is projected via the exact MAC projection \cite{Bell-Colella-Howell:1991} to obtain a discretely divergence-free face velocity field:
\begin{equation}
  U^{\text{mac}, n+1/2} = \mathbf{P}^{\text{mac}}(\bar{U}) = \bar{U} - \mathbf{G}^{\text{mac}}\left( (\mathbf{D}\mathbf{G}^{\text{mac}})^{-1} \mathbf{D}(\bar{U}) \right). \label{eq:MAC}
\end{equation}
Next, using the divergence-free normal MAC velocities $u^{\text{mac}, n+1/2}_{i+1/2,j}$ to upwind the scalar edge states:
\begin{equation}
  c^{n+1/2}_{i+1/2,j} =
  \begin{cases}
    \hat{c}_{i,j}^{x,+}, & u^{\text{mac}, n+1/2}_{i+1/2,j} > 0, \\
    \hat{c}_{i+1,j}^{x,-}, & u^{\text{mac}, n+1/2}_{i+1/2,j} < 0, \\
    \frac{1}{2}(\hat{c}_{i,j}^{x,+} + \hat{c}_{i+1,j}^{x,-}), & u^{\text{mac}, n+1/2}_{i+1/2,j} = 0,
  \end{cases}
\end{equation}
the time-centered scalar convective derivative is evaluated conservatively as
\begin{equation}
\begin{split}
  \nabla \cdot (c U)^{n+1/2}_{i,j} = \frac{1}{h}\bigl(
    & u^{\text{mac}, n+1/2}_{i+1/2,j} c^{n+1/2}_{i+1/2,j}
      - u^{\text{mac}, n+1/2}_{i-1/2,j} c^{n+1/2}_{i-1/2,j} \\
    & + v^{\text{mac}, n+1/2}_{i,j+1/2} c^{n+1/2}_{i,j+1/2}
      - v^{\text{mac}, n+1/2}_{i,j-1/2} c^{n+1/2}_{i,j-1/2} \bigr).
\end{split}
\end{equation}
Because $\mathbf{D}(U^{\text{mac}, n+1/2}) = 0$, this conservative discretization is strictly free-stream preserving \cite{almgrenETAL:1998}: a uniform concentration $c \equiv c_0$ with $R = 0$ remains invariant to machine precision. In the implicit scalar solve (\ref{eq:CN_scalar}), the time-centered reaction source term $R^{n+1/2}$ is evaluated using the upwinded face-averaged scalar state $c^{n+1/2}$ (for example, $R^{n+1/2} = -\lambda c^{n+1/2}$ for first-order decay $c(t) = c_0 e^{-\lambda t}$). All AMR refinement levels advance with a uniform timestep constrained by $\Delta t = \min(\Delta t_{\text{CFL}}, \Delta t_\nu)$, where $\Delta t_{\text{CFL}} = \sigma h / u^{\max}$ ($\sigma \le 1$) and $\Delta t_\nu = h^2 / \nu$ in viscous-dominated creeping regimes ($Re < 0.1$) \cite{Trebotich-Graves:2015}.

\section{Finite Volume Embedded Boundary Method}
\label{sec::FVM}

In grid cells intersected by the irregular solid boundary $\partial \Omega$, we construct finite volume approximations over cut-cell control volumes. Let $\Upsilon_{\mathbf{i}} = [(\mathbf{i} - \frac{1}{2}\mathbf{1})h, (\mathbf{i} + \frac{1}{2}\mathbf{1})h]$ denote a regular Cartesian cell for $\mathbf{i} \in \mathbb{Z}^D$. Intersecting $\Upsilon_{\mathbf{i}}$ with $\Omega$ yields the irregular fluid control volume $V_{\mathbf{i}} = \Upsilon_{\mathbf{i}} \cap \Omega$, cut coordinate faces $A_{\mathbf{i}\pm\frac{1}{2}\mathbf{e}^d}$, and the embedded boundary surface $A_{\mathbf{i}}^B = \partial \Omega \cap \Upsilon_{\mathbf{i}}$ (generalizing to multi-valued cells when sub-grid solid features divide $\Upsilon_{\mathbf{i}}$ into multiple control volumes). From an implicit function representation of the solid geometry, hierarchical divergence-theorem quadrature computes to $\mathcal{O}(h^2)$ accuracy \cite{Ligocki-Schwartz-Percelay-Colella:2008,SchwartzETAL:2015} the volume fraction $\kappa_{\mathbf{i}} = |V_{\mathbf{i}}|/h^D$, face and boundary area fractions $\alpha_{\mathbf{i}\pm\frac{1}{2}\mathbf{e}^d} = |A_{\mathbf{i}\pm\frac{1}{2}\mathbf{e}^d}|/h^{D-1}$ and $\alpha_{\mathbf{i}}^B = |A_{\mathbf{i}}^B|/h^{D-1}$, face and boundary centroids $\mathbf{x}_{\mathbf{i}\pm\frac{1}{2}\mathbf{e}^d}$ and $\mathbf{x}_{\mathbf{i}}^B$, and the outward unit normal $\mathbf{n}_{\mathbf{i}}^B$.

Applying the discrete divergence theorem over $V_{\mathbf{i}}$ gives the conservative cut-cell divergence of a flux $\mathbf{F}$:
\begin{equation}
  \mathbf{D}(\mathbf{F})_{\mathbf{i}} = \frac{1}{h \kappa_{\mathbf{i}}} \left[ \sum_{d=1}^D \left( \alpha_{\mathbf{i}+\frac{1}{2}\mathbf{e}^d} \widetilde{F}^d_{\mathbf{i}+\frac{1}{2}\mathbf{e}^d} - \alpha_{\mathbf{i}-\frac{1}{2}\mathbf{e}^d} \widetilde{F}^d_{\mathbf{i}-\frac{1}{2}\mathbf{e}^d} \right) + \alpha_{\mathbf{i}}^B F_{\mathbf{i}}^B \right], \label{eq:eb_div}
\end{equation}
where $\widetilde{F}^d_{\mathbf{i}\pm\frac{1}{2}\mathbf{e}^d}$ is linearly (in 2D) or bilinearly (in 3D) interpolated from neighboring face centers to the cut-face centroid $\mathbf{x}_{\mathbf{i}\pm\frac{1}{2}\mathbf{e}^d}$ \cite{Johansen-Colella:1998,Trebotich-Graves:2015}, and $F_{\mathbf{i}}^B$ is the outward normal flux across $A_{\mathbf{i}}^B$.

\subsection{Elliptic Operators and GPU-Accelerated Algebraic Multigrid}

Equation (\ref{eq:eb_div}) provides the conservative flux-based discretization for all elliptic operators in the algorithm:
\begin{itemize}
  \item \textbf{Pressure-Poisson projections (\ref{eq:CC_proj}) and (\ref{eq:MAC}):} $\mathbf{F} = \nabla \phi$ with homogeneous Neumann boundary flux $F_{\mathbf{i}}^B = \mathbf{n}_{\mathbf{i}}^B \cdot \nabla \phi = 0$ on no-flow embedded walls.
  \item \textbf{Scalar ADR Helmholtz solve (\ref{eq:CN_scalar}):} $\mathbf{F} = \mathcal{D} \nabla c$ with zero-flux Neumann boundary condition $F_{\mathbf{i}}^B = 0$ on inert walls (or prescribed reactive flux $F_{\mathbf{i}}^B = -R_s(c_{\mathbf{i}}^B)$ on mineral surfaces).
  \item \textbf{Viscous momentum Helmholtz solve (\ref{eq:CN_mom}):} $\mathbf{F} = \nu \nabla U$ with no-slip Dirichlet boundary condition $U = \mathbf{0}$ on $A_{\mathbf{i}}^B$. Here the normal gradient flux $F_{\mathbf{i}}^B = \nu \mathbf{n}_{\mathbf{i}}^B \cdot \nabla U$ at $\mathbf{x}_{\mathbf{i}}^B$ is reconstructed via a compact weighted least-squares linear system over $p=3$ (2D quadrant) or $p=7$ (3D octant) monotone-path neighbor cells selected by $\mathbf{n}_{\mathbf{i}}^B$ (excluding cell $\mathbf{i}$ itself), providing $\tau = \mathcal{O}(h)$ boundary flux accuracy that yields global $\mathcal{O}(h^2)$ solution convergence while remaining unconditionally stable in the Stokes limit and across steep boundary layers \cite{Johansen-Colella:1998,SCIDAC2007,Trebotich-Graves:2015}.
\end{itemize}

In realistic heterogeneous porous media---such as microtomography-derived rock cores, nanoscale shale pores, or tightly packed sphere columns---narrow pore throats, sharp cusps, multiply-connected channels, and semi-disconnected cavities expand standard 7-point 3D stencils to 27-point cut-cell stencils and cause geometric multigrid coarsening to stall or encounter localized Neumann null spaces \cite{CiSE2014,Trebotich:2024}. We overcome this limitation via a combined embedded boundary--algebraic multigrid (EB-AMG) strategy, assembling the sparse volume-weighted elliptic matrices across AMR levels and solving them via PETSc and hypre BoomerAMG \cite{CiSE2014,petsc-user-ref,Trebotich:2024}. On modern GPU-accelerated heterogeneous architectures such as OLCF Frontier, offloading these PETSc-hypre algebraic multigrid solves for both the flow and scalar advection-diffusion Helmholtz equations exploits high GPU memory bandwidth, shifting the parallel load-balancing sweet spot from one $32^3$-cell box per CPU core to $64$ boxes of $32^3$ cells per GPU Graphics Compute Die (GCD) per MPI rank and enabling resolved pore-scale transport simulations across hundreds of billions of degrees of freedom \cite{Trebotich:2024}.

\subsection{Volume-Weighted Scheme for Coupled Flow and Scalar Transport}
\label{sec::volweight}

Evaluating the explicit cut-cell convective derivative $\mathbf{D}(qU)_{\mathbf{i}}^C$ ($q \in \{U, c\}$) directly from (\ref{eq:eb_div}) introduces $1/\kappa_{\mathbf{i}}$, imposing a severe small-cell timestep penalty $\Delta t = \mathcal{O}(h \kappa_{\mathbf{i}}^{1/D} / u^{\max})$. While purely hyperbolic equations require conservative linear hybridization $\kappa \mathbf{D}^C + (1-\kappa)\mathbf{D}^{NC}$ with neighborhood mass redistribution \cite{Chern-Colella:1987,Pember-etal:1995,SciDAC2008,Trebotich-Graves:2015} (which remains necessary in the zero-diffusion limit $\mathcal{D} = 0$), for viscous flow ($\nu > 0$) and diffusive scalar transport ($\mathcal{D} > 0$) we avoid small-cell division altogether by exploiting the volume-weighted form of our finite volume elliptic solvers, $\kappa \mathcal{L}\varphi = \kappa \rho_{\text{rhs}}$ \cite{Trebotich-Graves:2015}.

Specifically, multiplying (\ref{eq:eb_div}) by $\kappa_{\mathbf{i}}$ yields the un-divided volume-weighted conservative advective flux sum:
\begin{equation}
  \kappa_{\mathbf{i}} \mathbf{D}(q U)_{\mathbf{i}}^C = \frac{1}{h} \sum_{d=1}^D \left( \alpha_{\mathbf{i}+\frac{1}{2}\mathbf{e}^d} \widetilde{(q U^d)}_{\mathbf{i}+\frac{1}{2}\mathbf{e}^d} - \alpha_{\mathbf{i}-\frac{1}{2}\mathbf{e}^d} \widetilde{(q U^d)}_{\mathbf{i}-\frac{1}{2}\mathbf{e}^d} \right), \qquad q \in \{U, c\}, \label{eq:vw_adv}
\end{equation}
since $U \cdot \mathbf{n}^B = 0$ on no-flow solid boundaries. This volume-weighted convective source enters directly into the right-hand sides of the volume-weighted Crank--Nicolson Helmholtz equations for momentum and scalar ADR:
\begin{align}
  \kappa \left( I - \frac{\nu \Delta t}{2} \Delta \right) U^{n+1,*} &= \kappa \left( U^n + \frac{\nu \Delta t}{2} \Delta U^n - \Delta t \, \mathbf{D}(U U)^{C, n+1/2} - \Delta t \, \nabla p^{n-1/2} \right), \label{eq:vw_mom} \\
  \kappa \left( I - \frac{\Delta t}{2} \nabla \cdot \mathcal{D}\nabla \right) c^{n+1} &= \kappa \left( c^n + \frac{\Delta t}{2} \nabla \cdot \mathcal{D}\nabla c^n - \Delta t \, \mathbf{D}(c U)^{C, n+1/2} + \Delta t \, R^{n+1/2} \right). \label{eq:vw_scalar}
\end{align}
Note that while momentum advection $\kappa \mathbf{D}(UU)^{C, n+1/2}$ may be omitted in creeping Stokes flows ($Re < 0.1$) \cite{Trebotich-Graves:2015}, scalar advection $\kappa \mathbf{D}(cU)^{C, n+1/2}$ is always retained because even low Reynolds number liquids typically exhibit large Schmidt numbers ($Sc = \nu / \mathcal{D} \sim 10^3$), yielding P\'eclet numbers $Pe = Re \cdot Sc \gg 1$ where scalar advection strongly dominates molecular diffusion.

Following (\ref{eq:vw_mom}), the approximate projection solves the volume-weighted pressure-correction Poisson problem ($\delta p = p^{n+1/2} - p^{n-1/2}$):
\begin{equation}
  \kappa \Delta (\delta p) = \frac{1}{\Delta t} \kappa \mathbf{D}(U^{n+1,*}), \qquad \kappa U^{n+1} = \kappa U^{n+1,*} - \Delta t \, \kappa \mathbf{G}(\delta p),
\end{equation}
using the conservative surface-integral cut-cell gradient $\kappa_{\mathbf{i}} \mathbf{G}(\delta p)_{\mathbf{i}} = h^{-D} \int_{\partial V_{\mathbf{i}}} \delta p \, \mathbf{n} \, dA$, followed for inertial flows ($Re > 0.1$) by conservative volume-weighted velocity normalization $U_{\mathbf{i}}^{n+1} = (\sum_{\mathbf{j} \in N(\mathbf{i})} \kappa_{\mathbf{j}} U_{\mathbf{j}}^{n+1}) / (\sum_{\mathbf{j} \in N(\mathbf{i})} \kappa_{\mathbf{j}})$ over monotone-path neighbors $N(\mathbf{i})$ \cite{Trebotich-Graves:2015}.

\subsection{\texorpdfstring{$L^\infty$}{L-infinity}-Norm Preserving Conservative Scalar Redistribution}
\label{sec::redistribution}

Because the transverse upwind slopes $(\delta_{d'}^T c)$ in Section~\ref{sec::hyperbolic} are unlimited to preserve second-order accuracy in smooth regions, small local undershoots or overshoots can arise near sharp concentration fronts or cut cells, producing updated scalar values outside physical bounds, e.g., $c^{n+1} \notin [0, 1]$. For reactive transport problems, even machine-small negative concentrations ($c < 0$) can cause fractional-order or stiff multi-component geochemical rate laws to fail, while overshoots ($c > 1$) violate physical saturation limits.

To enforce strict $L^\infty$-norm preservation ($0 \le c_{\mathbf{i}} \le 1$) without sacrificing mass conservation or incurring small-cell division instabilities, we redistribute any undershoot or overshoot mass from a root cell $\mathbf{i}$ into its monotone-path neighboring cells $\mathbf{j} \in N^*(\mathbf{i})$ within radius of influence $1$ (excluding $\mathbf{i}$ itself), adapting the mass-redistribution principle of \cite{hilditchColella:1997} to cut-cell finite volumes. For every cell $\mathbf{i}$, if $0 \le c_{\mathbf{i}} \le 1$, then $\delta m_{\mathbf{i}} = 0$; otherwise, we define the excess or deficit volume-weighted scalar mass $\delta m_{\mathbf{i}}$ and clip $c_{\mathbf{i}}$ to $[0,1]$:
\begin{equation}
  \text{if } c_{\mathbf{i}} < 0: \quad
  \begin{cases}
    \delta m_{\mathbf{i}} = \kappa_{\mathbf{i}} c_{\mathbf{i}}, \\
    c_{\mathbf{i}} \leftarrow \max(0, c_{\mathbf{i}}) = 0,
  \end{cases}
  \qquad\qquad
  \text{if } c_{\mathbf{i}} > 1: \quad
  \begin{cases}
    \delta m_{\mathbf{i}} = \kappa_{\mathbf{i}} (c_{\mathbf{i}} - 1), \\
    c_{\mathbf{i}} \leftarrow 1.
  \end{cases}
\end{equation}
The mass discrepancy $\delta m_{\mathbf{i}}$ is then conservatively redistributed across neighboring cells $\mathbf{j} \in N^*(\mathbf{i})$ via
\begin{align}
  c_{\mathbf{j}} &\leftarrow c_{\mathbf{j}} + \delta c_{\mathbf{i},\mathbf{j}}, \label{eq:redist_update} \\
  \delta c_{\mathbf{i},\mathbf{j}} &= \frac{\delta m_{\mathbf{i},\mathbf{j}}}{\kappa_{\mathbf{j}}}, \qquad \delta m_{\mathbf{i},\mathbf{j}} = w_{\mathbf{i},\mathbf{j}} \, \delta m_{\mathbf{i}}, \\
  w_{\mathbf{i},\mathbf{j}} &= \frac{\kappa_{\mathbf{j}} c_{\mathbf{j}}}{\sum_{\mathbf{k} \in N^*(\mathbf{i})} \kappa_{\mathbf{k}} c_{\mathbf{k}}}. \label{eq:redist_weights}
\end{align}
By inspection of (\ref{eq:redist_weights}), $\sum_{\mathbf{j} \in N^*(\mathbf{i})} w_{\mathbf{i},\mathbf{j}} = 1$, ensuring exact conservation of total volume-weighted scalar mass $\sum_{\mathbf{m}} \kappa_{\mathbf{m}} c_{\mathbf{m}}$:
\begin{equation}
  \sum_{\mathbf{j} \in N^*(\mathbf{i})} \kappa_{\mathbf{j}} \delta c_{\mathbf{i},\mathbf{j}} = \sum_{\mathbf{j} \in N^*(\mathbf{i})} \delta m_{\mathbf{i},\mathbf{j}} = \delta m_{\mathbf{i}}.
\end{equation}
Crucially, substituting (\ref{eq:redist_weights}) into $\delta c_{\mathbf{i},\mathbf{j}} = \delta m_{\mathbf{i},\mathbf{j}} / \kappa_{\mathbf{j}}$ cancels the neighbor volume fraction $\kappa_{\mathbf{j}}$ analytically:
\begin{equation}
  \delta c_{\mathbf{i},\mathbf{j}} = \frac{c_{\mathbf{j}}}{\sum_{\mathbf{k} \in N^*(\mathbf{i})} \kappa_{\mathbf{k}} c_{\mathbf{k}}} \, \delta m_{\mathbf{i}},
\end{equation}
eliminating any possibility of small-cell division when $\kappa_{\mathbf{j}} \ll 1$. In the rare edge case where all neighboring cells within radius $1$ are already fully saturated ($c_{\mathbf{j}} = 1$) and cannot absorb positive $\delta m_{\mathbf{i}}$ without exceeding $1$ (or all have $c_{\mathbf{j}} = 0$ for $\delta m_{\mathbf{i}} < 0$), the radius of influence can be expanded; in our numerical experiments, any truncated residual in such cases lies at machine roundoff ($\sim 10^{-15}$).

\section{Results}
\label{sec::results}

The coupled flow and scalar ADR algorithm is implemented in the Chombo adaptive embedded boundary software framework \cite{Trebotich-Graves:2015,Trebotich:2024}. Below we demonstrate formal second-order convergence in 2D and 3D cut-cell domains, followed by 2D and 3D simulations of advective, diffusive, and reactive scalar transport in complex porous geometries with dynamic AMR.

\subsection{Accuracy and Convergence Verification}

To verify the order of accuracy of the coupled flow and scalar ADR solver in irregular cut-cell geometries, we simulate an unsteady Gaussian vortex transporting an eccentric advected-diffused-reacting Gaussian scalar distribution inside an embedded circular cylinder (2D) and sphere (3D) centered at $\mathbf{x}_0$. Defining the radial vortex profile
\begin{equation}
  \omega(r) = e^{-20(4r - 0.5)^2},
\end{equation}
where $r = |\mathbf{x} - \mathbf{x}_0|$, the initial velocity is prescribed in 2D as
\begin{equation}
  u(\mathbf{x}, 0) = -\omega(r)\frac{y - y_0}{r}, \qquad v(\mathbf{x}, 0) = \omega(r)\frac{x - x_0}{r},
\end{equation}
and in 3D as
\begin{equation}
\begin{split}
  \nabla \cdot (c U)^{n+1/2}_{i,j} = \frac{1}{h}\Bigl[
    & \bigl(u^{\text{mac}, n+1/2}_{i+1/2,j} c^{n+1/2}_{i+1/2,j}
      - u^{\text{mac}, n+1/2}_{i-1/2,j} c^{n+1/2}_{i-1/2,j}\bigr) \\
    & + \bigl(v^{\text{mac}, n+1/2}_{i,j+1/2} c^{n+1/2}_{i,j+1/2}
      - v^{\text{mac}, n+1/2}_{i,j-1/2} c^{n+1/2}_{i,j-1/2}\bigr) \Bigr].
\end{split}
\end{equation}
The scalar concentration is initialized as an off-center Gaussian centered at $\hat{\mathbf{x}}_0 = 1.2 \mathbf{x}_0$:
\begin{equation}
  c(\mathbf{x}, 0) = \exp\left( -\frac{1}{2}\left(\frac{\hat{r}}{0.075}\right)^2 \right), \qquad \hat{r} = |\mathbf{x} - \hat{\mathbf{x}}_0|,
\end{equation}
at Reynolds number $Re = 5$ based on vortex strength and sphere diameter.

Solution errors are measured via standard Richardson extrapolation \cite{Richardson:1911,Miller-Trebotich:2012,Trebotich-Graves:2015,Miller-Trebotich:2026} across successive mesh refinements evolved to a common stopping time. Tables~\ref{tab:2D_L1}, \ref{tab:2D_L2}, and \ref{tab:2D_Linf} display the 2D convergence rates in the $L_1$, $L_2$, and $L_\infty$ norms for 512 steps at finest resolution $h = 1/2048$ with fixed $\Delta t = 2.5 \times 10^{-4}$ (CFL $\sigma = 0.5$). All velocity components, pressure gradient components (using one additional projection iterate at update), and the reactive scalar $c$ converge cleanly at second order ($\approx 1.97$--$2.00$) in every norm.

\begin{table}[htbp]
\centering
\caption{2D solution error convergence rates in the $L_1$-norm for $h = \frac{1}{2048}$.}
\label{tab:2D_L1}
\begin{tabular}{lccccc}
\toprule
Variable & $e_{8h \rightarrow 4h}$ & Order & $e_{4h \rightarrow 2h}$ & Order & $e_{2h \rightarrow h}$ \\
\midrule
$u$          & $1.781614 \times 10^{-5}$ & 1.981 & $4.513495 \times 10^{-6}$ & 1.990 & $1.135840 \times 10^{-6}$ \\
$v$          & $1.788296 \times 10^{-5}$ & 1.981 & $4.529397 \times 10^{-6}$ & 1.991 & $1.139716 \times 10^{-6}$ \\
$\nabla^x p$ & $1.245135 \times 10^{-4}$ & 1.998 & $3.117580 \times 10^{-5}$ & 1.999 & $7.798800 \times 10^{-6}$ \\
$\nabla^y p$ & $1.245125 \times 10^{-4}$ & 1.998 & $3.117575 \times 10^{-5}$ & 1.999 & $7.798797 \times 10^{-6}$ \\
$c$          & $9.002771 \times 10^{-6}$ & 1.976 & $2.287886 \times 10^{-6}$ & 1.983 & $5.787438 \times 10^{-7}$ \\
\bottomrule
\end{tabular}
\end{table}

\begin{table}[htbp]
\centering
\caption{2D solution error convergence rates in the $L_2$-norm for $h = \frac{1}{2048}$.}
\label{tab:2D_L2}
\begin{tabular}{lccccc}
\toprule
Variable & $e_{8h \rightarrow 4h}$ & Order & $e_{4h \rightarrow 2h}$ & Order & $e_{2h \rightarrow h}$ \\
\midrule
$u$          & $2.997859 \times 10^{-5}$ & 1.977 & $7.613610 \times 10^{-6}$ & 1.989 & $1.918581 \times 10^{-6}$ \\
$v$          & $3.011462 \times 10^{-5}$ & 1.978 & $7.645604 \times 10^{-6}$ & 1.989 & $1.926329 \times 10^{-6}$ \\
$\nabla^x p$ & $2.672975 \times 10^{-4}$ & 1.997 & $6.696069 \times 10^{-5}$ & 1.999 & $1.675127 \times 10^{-5}$ \\
$\nabla^y p$ & $2.672958 \times 10^{-4}$ & 1.997 & $6.696059 \times 10^{-5}$ & 1.999 & $1.675127 \times 10^{-5}$ \\
$c$          & $2.696351 \times 10^{-5}$ & 1.959 & $6.934852 \times 10^{-6}$ & 1.972 & $1.767357 \times 10^{-6}$ \\
\bottomrule
\end{tabular}
\end{table}

\begin{table}[htbp]
\centering
\caption{2D solution error convergence rates in the $L_\infty$-norm for $h = \frac{1}{2048}$.}
\label{tab:2D_Linf}
\begin{tabular}{lccccc}
\toprule
Variable & $e_{8h \rightarrow 4h}$ & Order & $e_{4h \rightarrow 2h}$ & Order & $e_{2h \rightarrow h}$ \\
\midrule
$u$          & $1.234211 \times 10^{-4}$ & 1.980 & $3.129091 \times 10^{-5}$ & 1.990 & $7.878456 \times 10^{-6}$ \\
$v$          & $1.237856 \times 10^{-4}$ & 1.980 & $3.138271 \times 10^{-5}$ & 1.990 & $7.899819 \times 10^{-6}$ \\
$\nabla^x p$ & $1.396595 \times 10^{-3}$ & 1.995 & $3.504449 \times 10^{-4}$ & 1.998 & $8.771770 \times 10^{-5}$ \\
$\nabla^y p$ & $1.396573 \times 10^{-3}$ & 1.995 & $3.504435 \times 10^{-4}$ & 1.998 & $8.771761 \times 10^{-5}$ \\
$c$          & $3.064036 \times 10^{-4}$ & 1.960 & $7.876501 \times 10^{-5}$ & 1.980 & $1.996617 \times 10^{-5}$ \\
\bottomrule
\end{tabular}
\end{table}

Tables~\ref{tab:3D_L1}, \ref{tab:3D_L2}, and \ref{tab:3D_Linf} show the corresponding 3D convergence rates inside a sphere up to finest resolution $h = 1/256$ (64 steps at $\Delta t = 5.0 \times 10^{-4}$, CFL $\sigma = 0.5$). Second-order convergence is achieved across all variables and norms, with the scalar field $c$ reaching an $L_\infty$ convergence order of $1.990$ on the finest grid pair.

\begin{table}[htbp]
\centering
\caption{3D solution error convergence rates in the $L_1$-norm for $h = \frac{1}{256}$.}
\label{tab:3D_L1}
\begin{tabular}{lccccc}
\toprule
Variable & $e_{8h \rightarrow 4h}$ & Order & $e_{4h \rightarrow 2h}$ & Order & $e_{2h \rightarrow h}$ \\
\midrule
$u$          & $1.071815 \times 10^{-3}$ & 1.865 & $2.941499 \times 10^{-4}$ & 1.948 & $7.623080 \times 10^{-5}$ \\
$v$          & $1.069533 \times 10^{-3}$ & 1.864 & $2.937195 \times 10^{-4}$ & 1.948 & $7.613267 \times 10^{-5}$ \\
$w$          & $1.068955 \times 10^{-3}$ & 1.865 & $2.933635 \times 10^{-4}$ & 1.948 & $7.603024 \times 10^{-5}$ \\
$\nabla^x p$ & $1.593183 \times 10^{-2}$ & 1.806 & $4.556606 \times 10^{-3}$ & 1.933 & $1.192892 \times 10^{-3}$ \\
$\nabla^y p$ & $1.592733 \times 10^{-2}$ & 1.805 & $4.556155 \times 10^{-3}$ & 1.933 & $1.192860 \times 10^{-3}$ \\
$\nabla^z p$ & $1.593025 \times 10^{-2}$ & 1.806 & $4.556234 \times 10^{-3}$ & 1.933 & $1.192863 \times 10^{-3}$ \\
$c$          & $1.676088 \times 10^{-4}$ & 1.973 & $4.269609 \times 10^{-5}$ & 1.974 & $1.086559 \times 10^{-5}$ \\
\bottomrule
\end{tabular}
\end{table}

\begin{table}[htbp]
\centering
\caption{3D solution error convergence rates in the $L_2$-norm for $h = \frac{1}{256}$.}
\label{tab:3D_L2}
\begin{tabular}{lccccc}
\toprule
Variable & $e_{8h \rightarrow 4h}$ & Order & $e_{4h \rightarrow 2h}$ & Order & $e_{2h \rightarrow h}$ \\
\midrule
$u$          & $2.294986 \times 10^{-3}$ & 1.846 & $6.382495 \times 10^{-4}$ & 1.900 & $1.709917 \times 10^{-4}$ \\
$v$          & $2.288364 \times 10^{-3}$ & 1.847 & $6.361839 \times 10^{-4}$ & 1.900 & $1.704523 \times 10^{-4}$ \\
$w$          & $2.287161 \times 10^{-3}$ & 1.847 & $6.357047 \times 10^{-4}$ & 1.900 & $1.703239 \times 10^{-4}$ \\
$\nabla^x p$ & $4.846120 \times 10^{-2}$ & 1.748 & $1.442698 \times 10^{-2}$ & 1.922 & $3.808233 \times 10^{-3}$ \\
$\nabla^y p$ & $4.845033 \times 10^{-2}$ & 1.748 & $1.442543 \times 10^{-2}$ & 1.921 & $3.808121 \times 10^{-3}$ \\
$\nabla^z p$ & $4.843998 \times 10^{-2}$ & 1.748 & $1.442312 \times 10^{-2}$ & 1.921 & $3.807923 \times 10^{-3}$ \\
$c$          & $7.418195 \times 10^{-4}$ & 1.928 & $1.949701 \times 10^{-4}$ & 1.952 & $5.039015 \times 10^{-5}$ \\
\bottomrule
\end{tabular}
\end{table}

\begin{table}[htbp]
\centering
\caption{3D solution error convergence rates in the $L_\infty$-norm for $h = \frac{1}{256}$.}
\label{tab:3D_Linf}
\begin{tabular}{lccccc}
\toprule
Variable & $e_{8h \rightarrow 4h}$ & Order & $e_{4h \rightarrow 2h}$ & Order & $e_{2h \rightarrow h}$ \\
\midrule
$u$          & $1.891858 \times 10^{-2}$ & 1.841 & $5.280958 \times 10^{-3}$ & 1.781 & $1.536950 \times 10^{-3}$ \\
$v$          & $1.903841 \times 10^{-2}$ & 1.849 & $5.285737 \times 10^{-3}$ & 1.803 & $1.514318 \times 10^{-3}$ \\
$w$          & $1.911926 \times 10^{-2}$ & 1.846 & $5.319278 \times 10^{-3}$ & 1.793 & $1.534994 \times 10^{-3}$ \\
$\nabla^x p$ & $4.893581 \times 10^{-1}$ & 1.565 & $1.653736 \times 10^{-1}$ & 1.868 & $4.529462 \times 10^{-2}$ \\
$\nabla^y p$ & $4.880882 \times 10^{-1}$ & 1.562 & $1.652861 \times 10^{-1}$ & 1.868 & $4.528107 \times 10^{-2}$ \\
$\nabla^z p$ & $4.886462 \times 10^{-1}$ & 1.564 & $1.653033 \times 10^{-1}$ & 1.868 & $4.528735 \times 10^{-2}$ \\
$c$          & $1.448532 \times 10^{-2}$ & 1.873 & $3.955530 \times 10^{-3}$ & 1.990 & $9.960400 \times 10^{-4}$ \\
\bottomrule
\end{tabular}
\end{table}

\subsection{Reactive Scalar Transport Simulations in Complex Porous Geometries}

We demonstrate the coupled incompressible flow and scalar ADR algorithm across 2D and 3D packed-bed porous media geometries, progressing from uniform-grid comparisons to dynamically refined channels, a 3D sphere-packed column, and a complementary planar microreactor invasion benchmark. In all simulations below, flow is directed from left to right along the $x$-axis in CGS units with water kinematic viscosity $\nu = 0.01~\text{cm}^2/\text{s}$, scalar diffusivity $\mathcal{D} = 1 \times 10^{-5}~\text{cm}^2/\text{s}$ ($Sc = \nu / \mathcal{D} = 10^3$), mean inflow velocity $\bar{u} = 1~\text{cm/s}$ (parabolic Poiseuille inflow in 2D, uniform inflow in 3D), scalar inflow concentration $\bar{c} = 1$, and initial interior concentration $c^0 = 0$, unless otherwise noted. For inertial cases ($Re > 0.1$), the advective CFL number is $\sigma = 0.75$.

\subsubsection{\texorpdfstring{Comparison of Advection, Advection-Diffusion, and ADR in a 2D Packed Bed ($Re = 1$)}{Comparison of Advection, Advection-Diffusion, and ADR in a 2D Packed Bed (Re = 1)}}

We first compare pure scalar advection ($\mathcal{D} = 0, R = 0$), advection-diffusion ($R = 0$), and advection-diffusion-reaction ($R = -\lambda c$) in a $1~\text{cm}$ long channel packed with 80 circular cylinders of radius $250~\mu\text{m}$ at uniform mesh spacing $h = 1/512~\text{cm}$ ($\approx 20~\mu\text{m}$) and inlet Reynolds number $Re = 1$ ($Pe = 10^3$) (Figure~\ref{fig::2DADR80}). All cases are evolved to physical time $t = 50~\text{s}$.

In both pure advection and advection-diffusion, the primary concentration fingers reach nearly identical streamwise positions at $t = 50~\text{s}$, although molecular diffusion visibly smooths transverse concentration gradients along the edges of the pore-scale fingers; at steady state, both non-reacting regimes saturate the entire pore space to $c = 1$ to within machine roundoff. Introducing first-order decay kinetics $R(c) = -\lambda c$ alters both the penetration depth and internal pore-throat saturation depending on the Damk\"ohler timescale relative to the non-reacting half-breakthrough rate $\lambda_{1/2} = \ln 2 / t_{1/2} \approx 0.025~\text{s}^{-1}$. For slow decay ($\lambda = 0.005~\text{s}^{-1}$), the front approaches the non-reacting advection-diffusion profile, whereas rapid decay ($\lambda = 0.05~\text{s}^{-1}$) arrests peak scalar values near the inlet. At the intermediate rate $\lambda = 0.025~\text{s}^{-1}$, the leading fingers lag the non-reacting front and peak concentration ($c \approx 1$) fails to infiltrate stagnant inter-cylinder pore throats, establishing a nontrivial dynamic reaction-transport equilibrium while strictly preserving $c \in [0,1]$ everywhere.

\begin{figure}[p]
\centering
\includegraphics[width=0.98\textwidth]{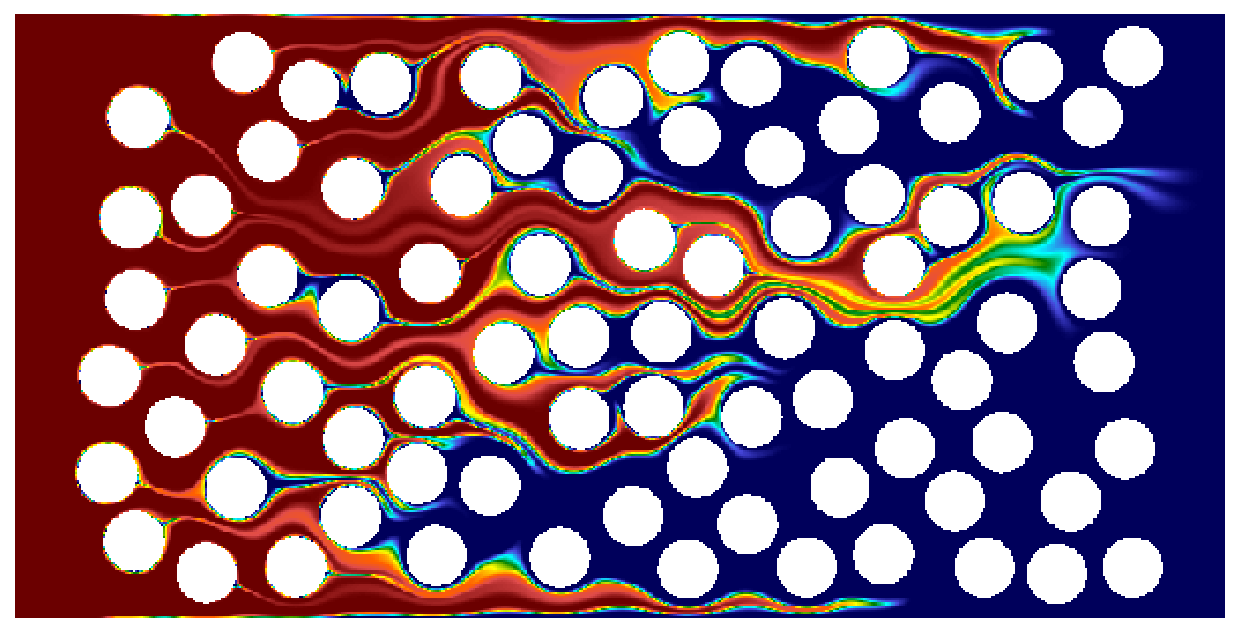}\\[4pt]
\includegraphics[width=0.98\textwidth]{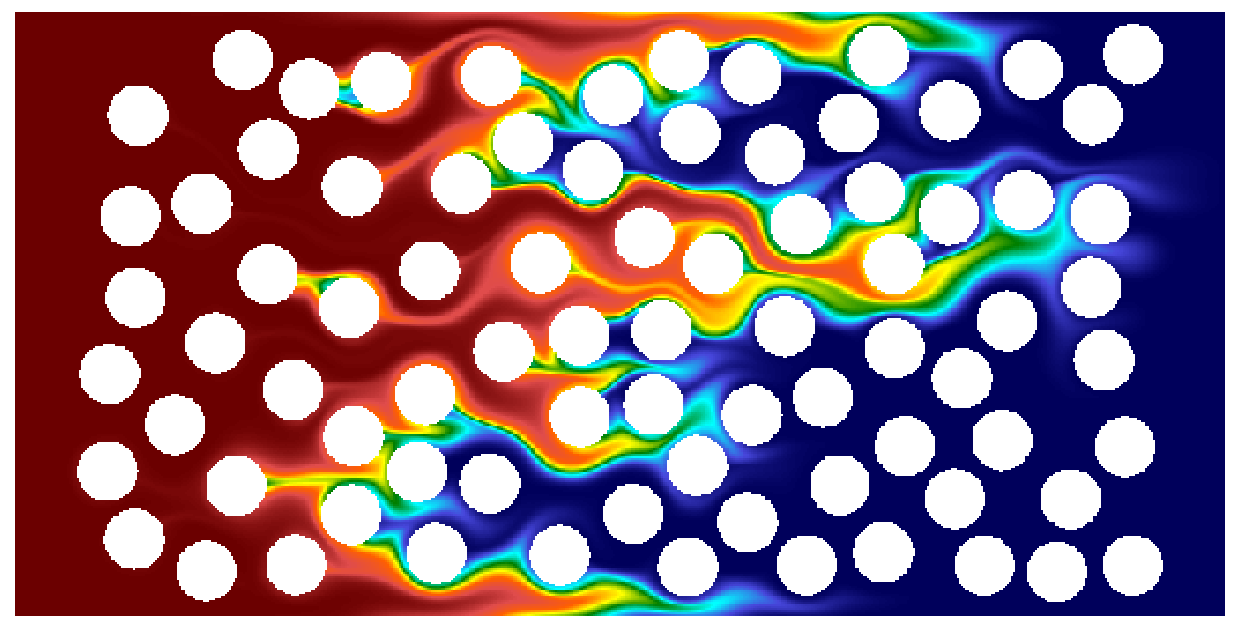}\\[4pt]
\includegraphics[width=0.98\textwidth]{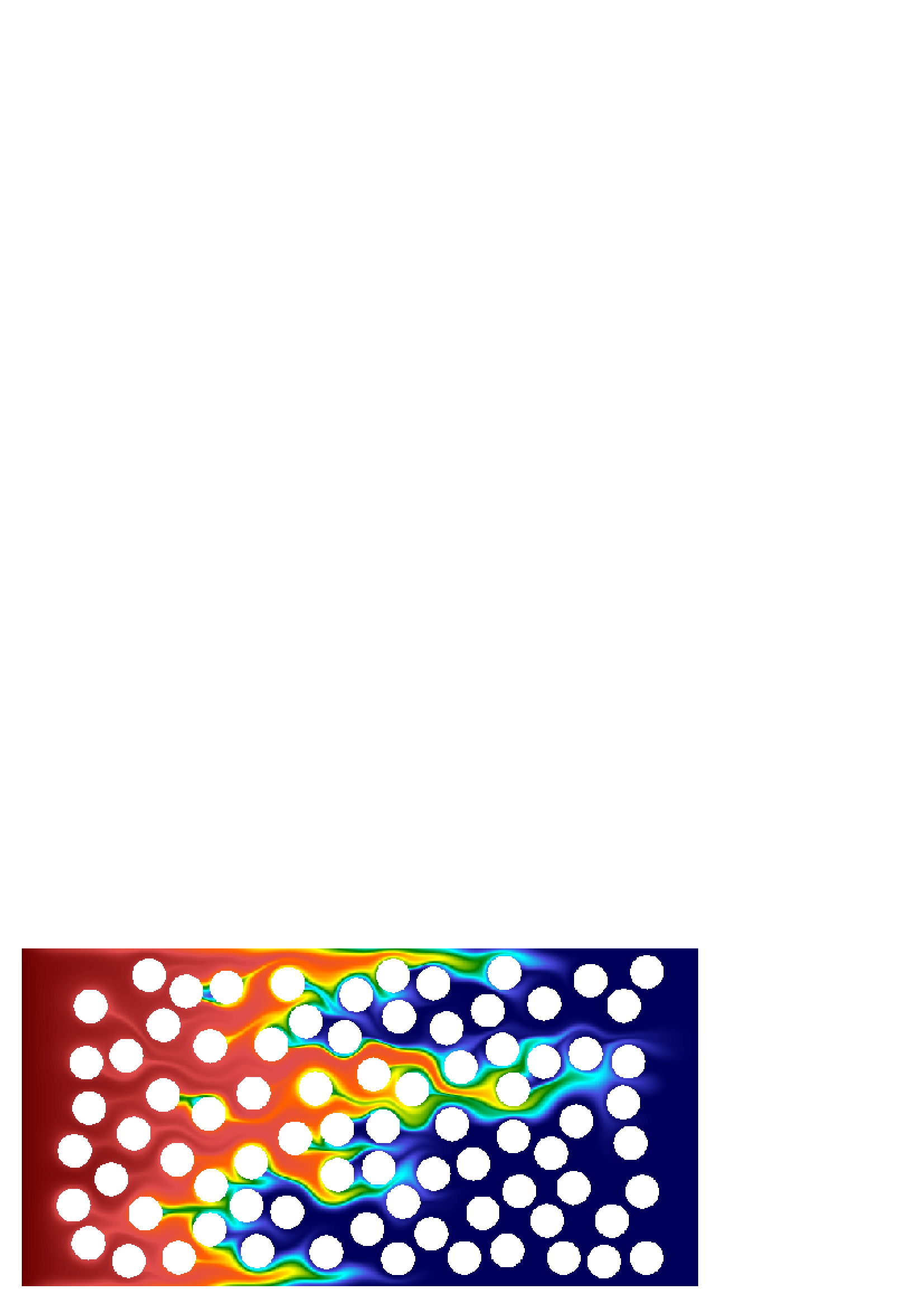}
\caption{2D scalar transport in a channel packed with 80 cylinders at $t = 50~\text{s}$ ($Re = 1$): pure advection, advection-diffusion, and ADR with $\lambda = 0.005~\text{s}^{-1}$. Scalar range: $0$ (blue) to $1$ (red).}
\label{fig::2DADR80}
\end{figure}

\begin{figure}[p]
\centering
\includegraphics[width=0.98\textwidth]{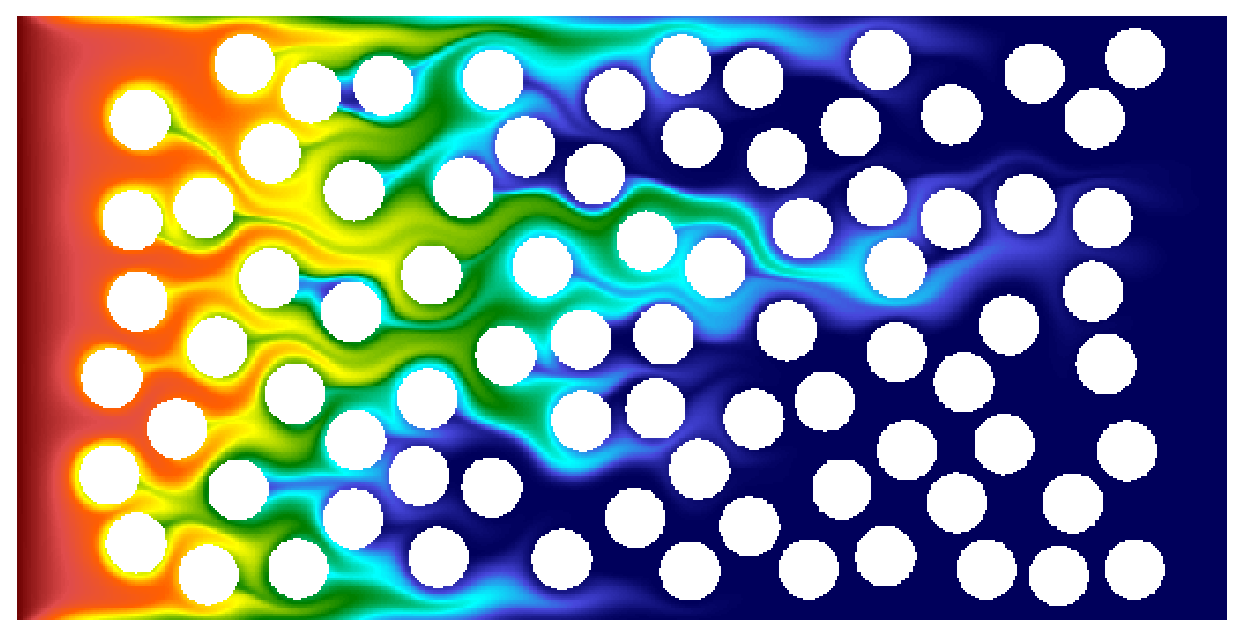}\\[4pt]
\includegraphics[width=0.98\textwidth]{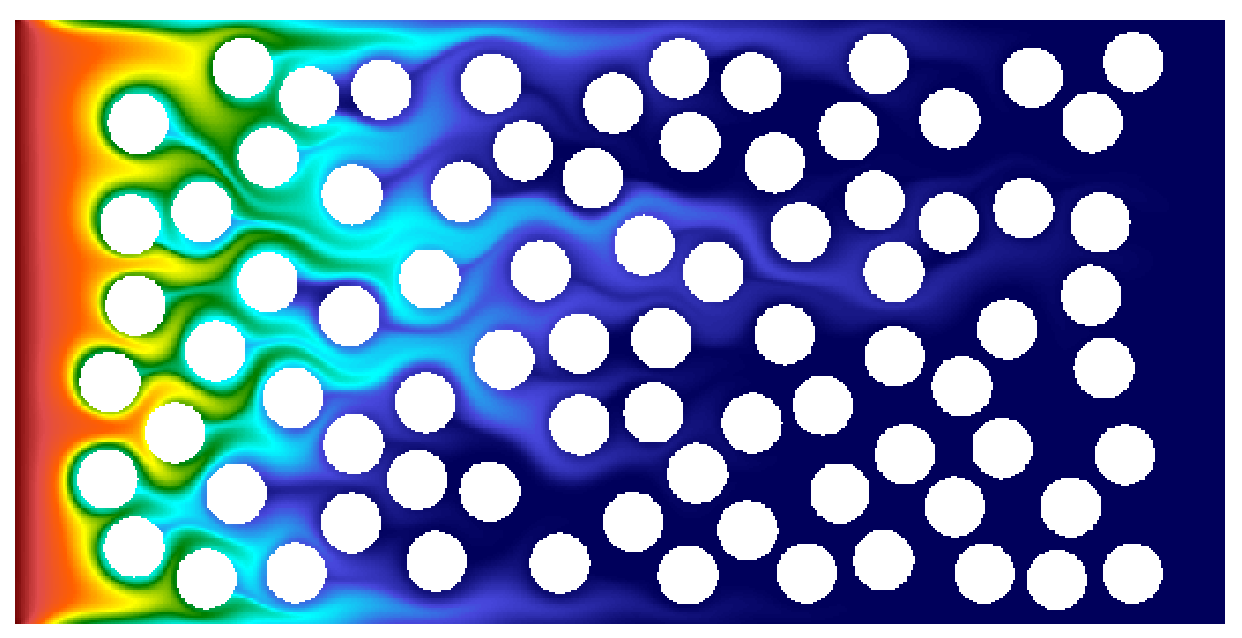}
\caption{Continuation of Figure~\ref{fig::2DADR80}: 2D ADR with $\lambda = 0.025$ (top) and $0.05~\text{s}^{-1}$ (bottom) at $t = 50~\text{s}$ ($Re = 1$).}
\label{fig::2DADR80_cont}
\end{figure}

\subsubsection{\texorpdfstring{Dynamic AMR Front Tracking in Confined ($Re = 0.1$) and Tightly Packed ($Re = 5$) Channels}{Dynamic AMR Front Tracking in Confined (Re = 0.1) and Tightly Packed (Re = 5) Channels}}

\begin{figure}[!htbp]
\centering
\includegraphics[width=0.45\textwidth,height=0.15\textheight,keepaspectratio]{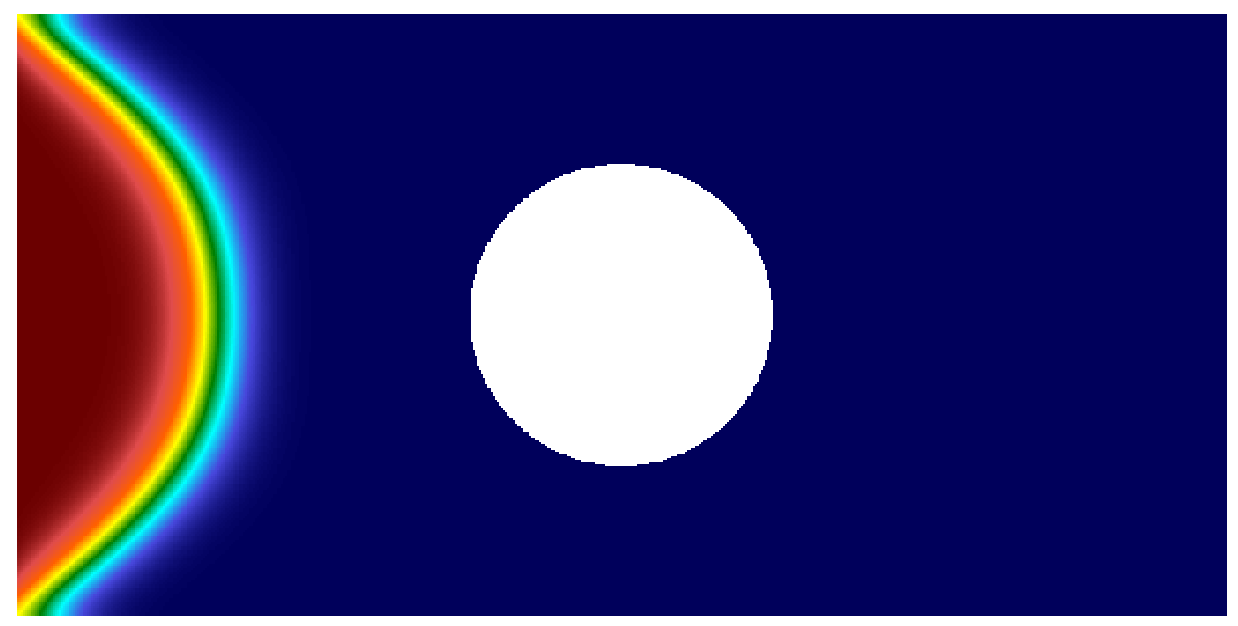}
\includegraphics[width=0.45\textwidth,height=0.15\textheight,keepaspectratio]{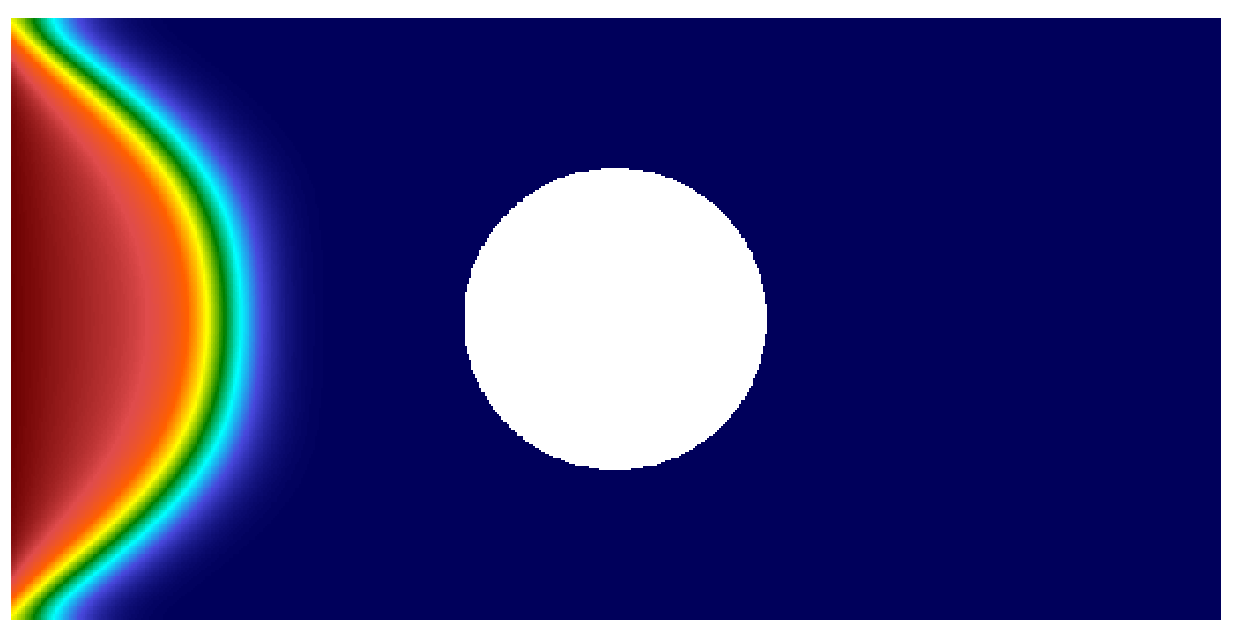}\\[2pt]
\includegraphics[width=0.45\textwidth,height=0.15\textheight,keepaspectratio]{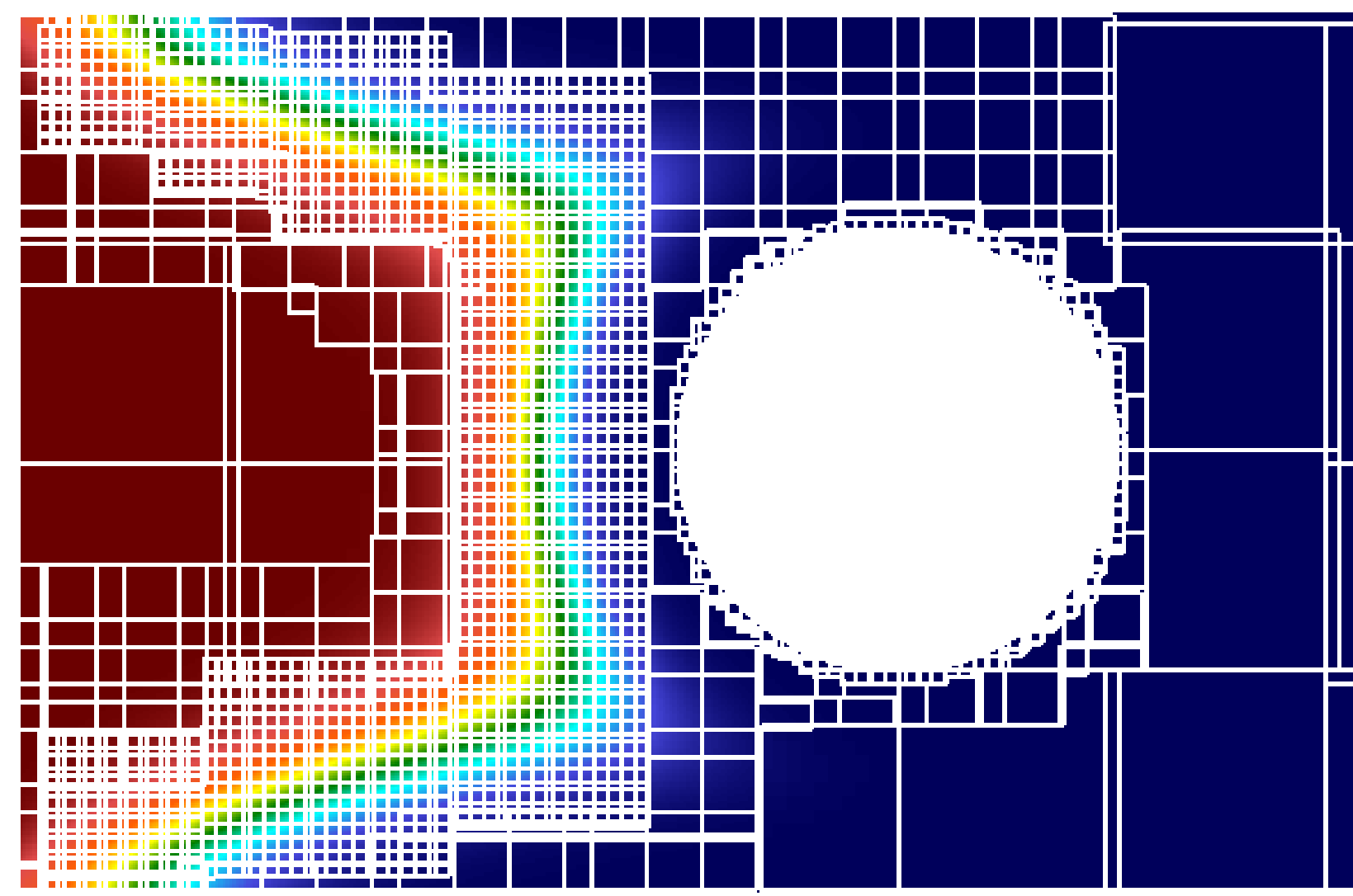}
\includegraphics[width=0.45\textwidth,height=0.15\textheight,keepaspectratio]{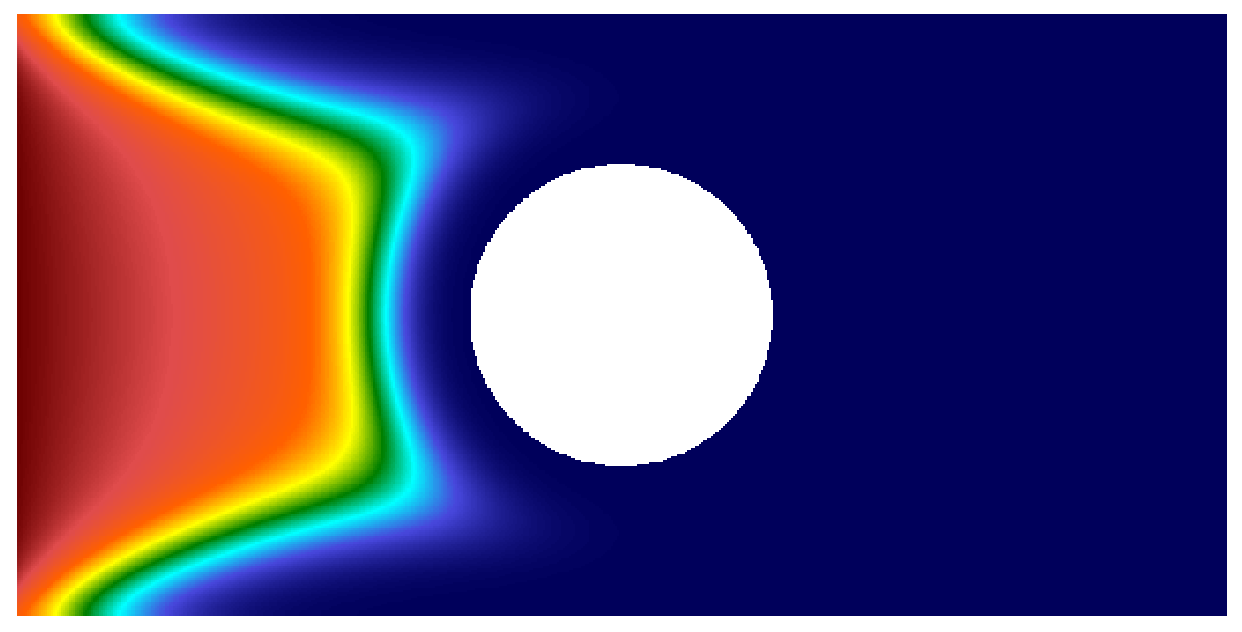}\\[2pt]
\includegraphics[width=0.45\textwidth,height=0.15\textheight,keepaspectratio]{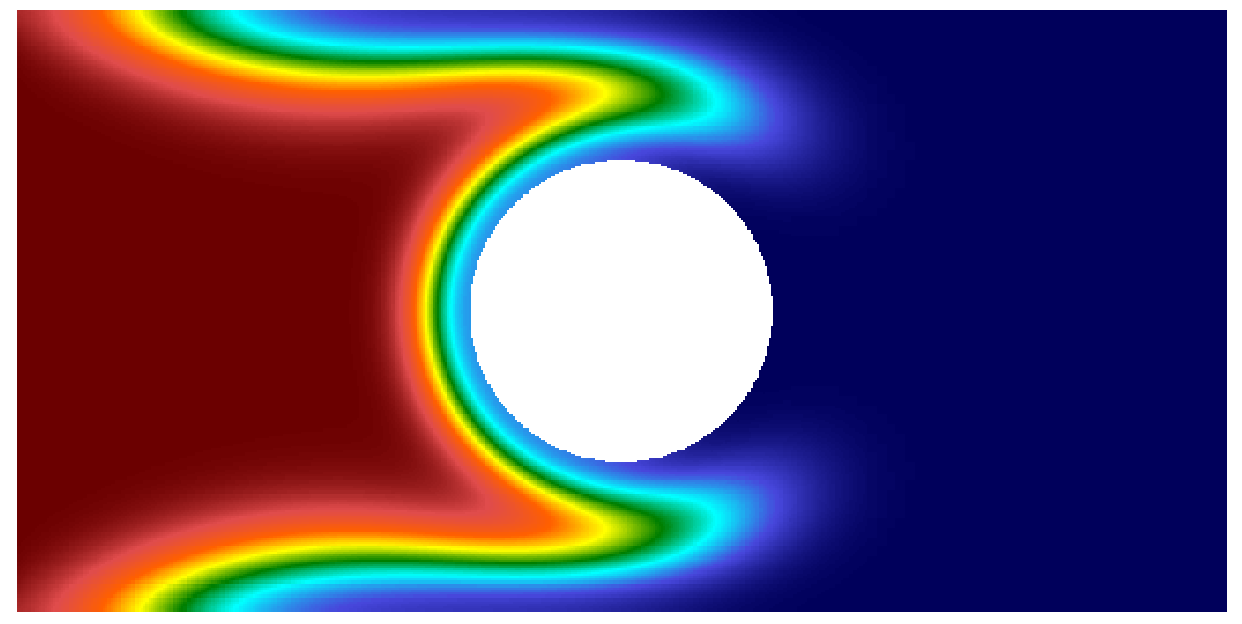}
\includegraphics[width=0.45\textwidth,height=0.15\textheight,keepaspectratio]{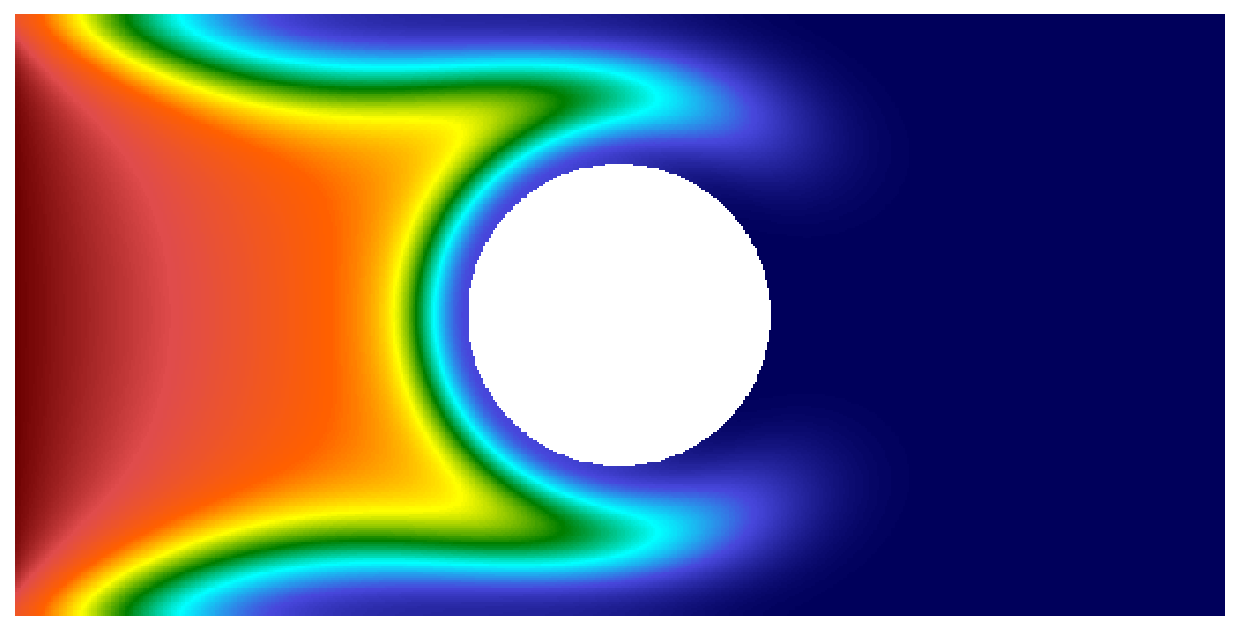}\\[2pt]
\includegraphics[width=0.45\textwidth,height=0.15\textheight,keepaspectratio]{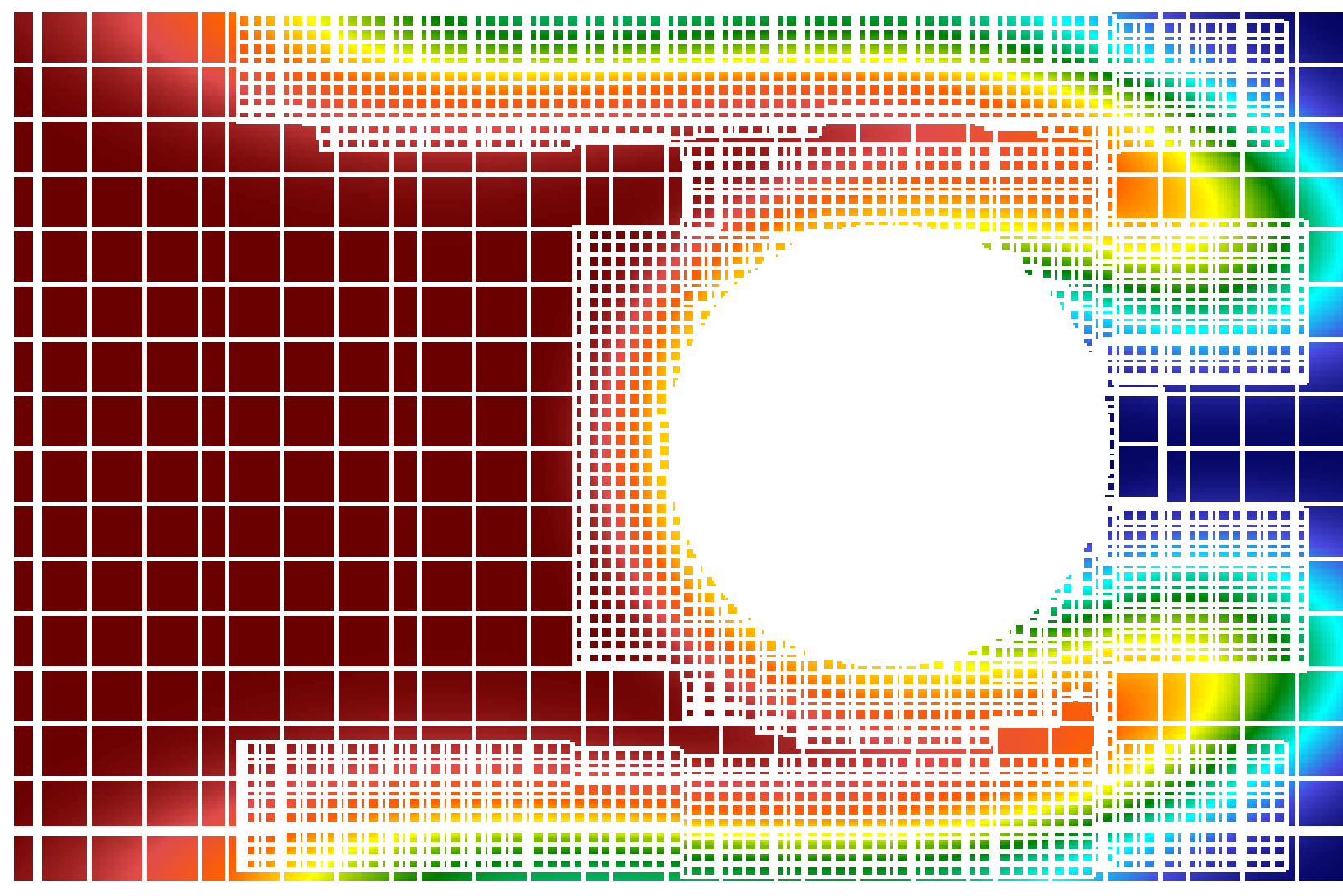}
\includegraphics[width=0.45\textwidth,height=0.15\textheight,keepaspectratio]{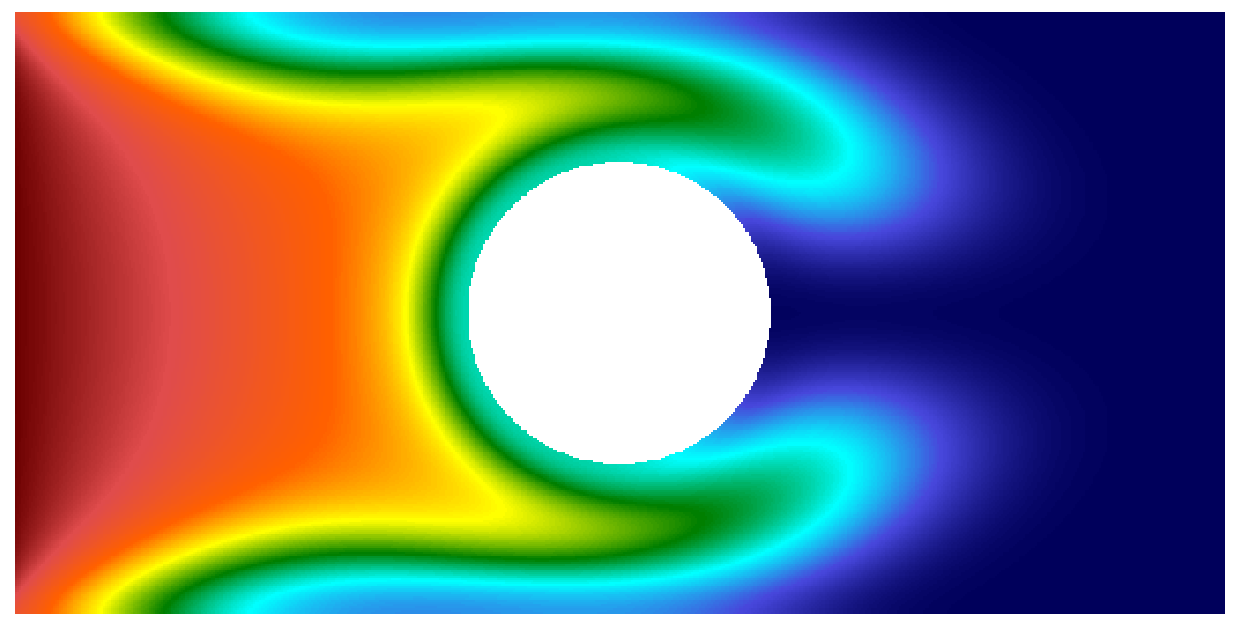}\\[2pt]
\includegraphics[width=0.45\textwidth,height=0.15\textheight,keepaspectratio]{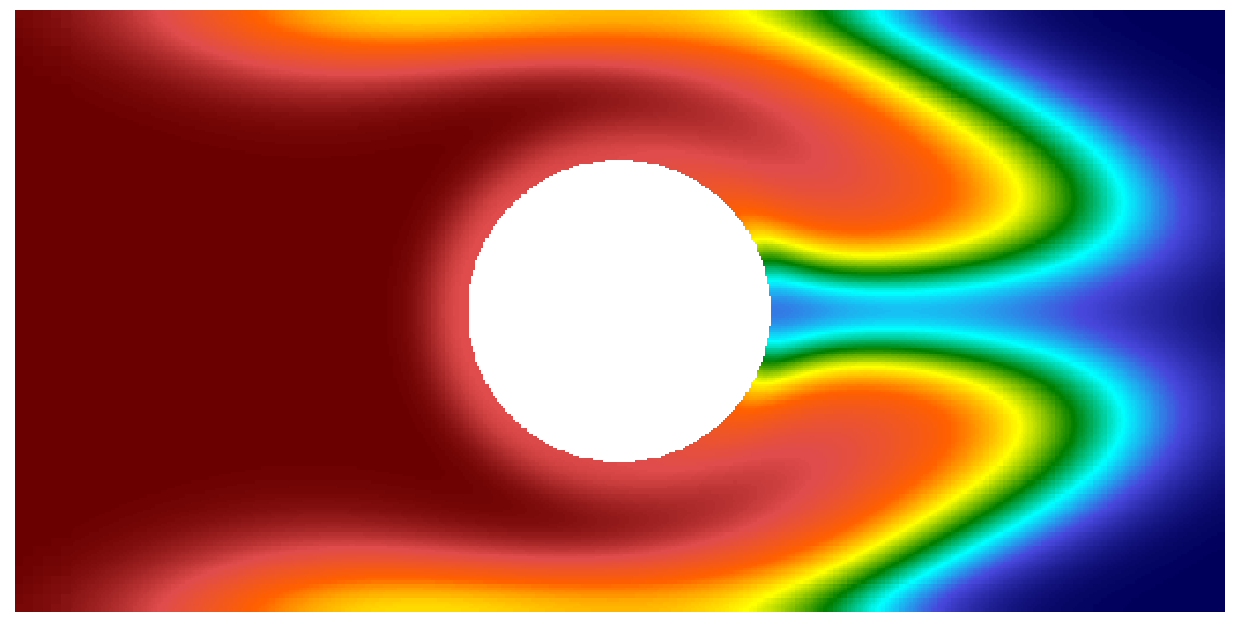}
\includegraphics[width=0.45\textwidth,height=0.15\textheight,keepaspectratio]{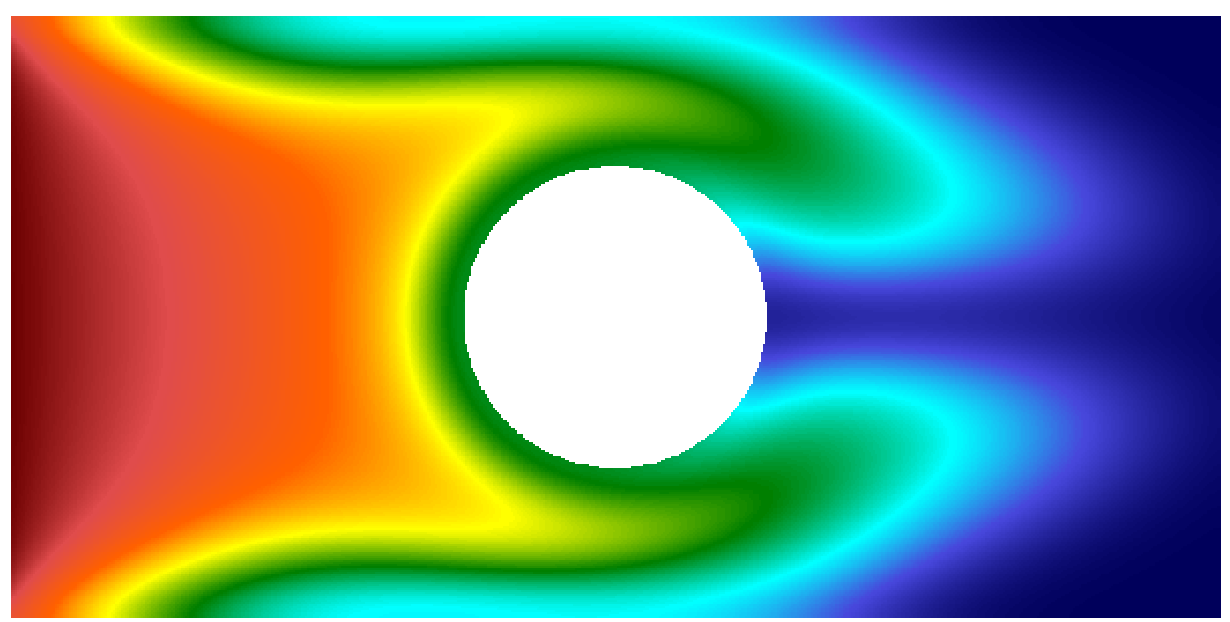}
\caption{2D adaptive advection-diffusion (left) and ADR with $\lambda = 8.66~\text{s}^{-1}$ (right) past a confined cylinder ($Re = 0.1$, $h_{\text{fine}} = 2~\mu\text{m}$).}
\label{fig::sphereamr}
\end{figure}

To demonstrate the efficiency of coupling the embedded boundary ADR solver with dynamic block-structured AMR, we first simulate 2D flow and scalar transport past a single cylinder of radius $25~\mu\text{m}$ confined within a $200~\mu\text{m} \times 100~\mu\text{m}$ microchannel at $Re = 0.1$ (Figure~\ref{fig::sphereamr}). Comparing non-reacting advection-diffusion against reacting ADR with $\lambda = 8.66~\text{s}^{-1}$ (chosen from $t_{1/2} \approx 0.16~\text{s}$) across $t \in [0.025, 0.124]~\text{s}$, we add two levels of factor-4 AMR ($h_{\text{fine}} = 2~\mu\text{m}$, maximum block size $16^2$ cells), tagging cells dynamically where $|\nabla c| > 0.01$. Fine grid patches track the curving concentration front tightly around the cylinder boundary layer.

\begin{figure}[!htbp]
\centering
\includegraphics[width=0.23\textwidth,height=0.22\textheight,keepaspectratio]{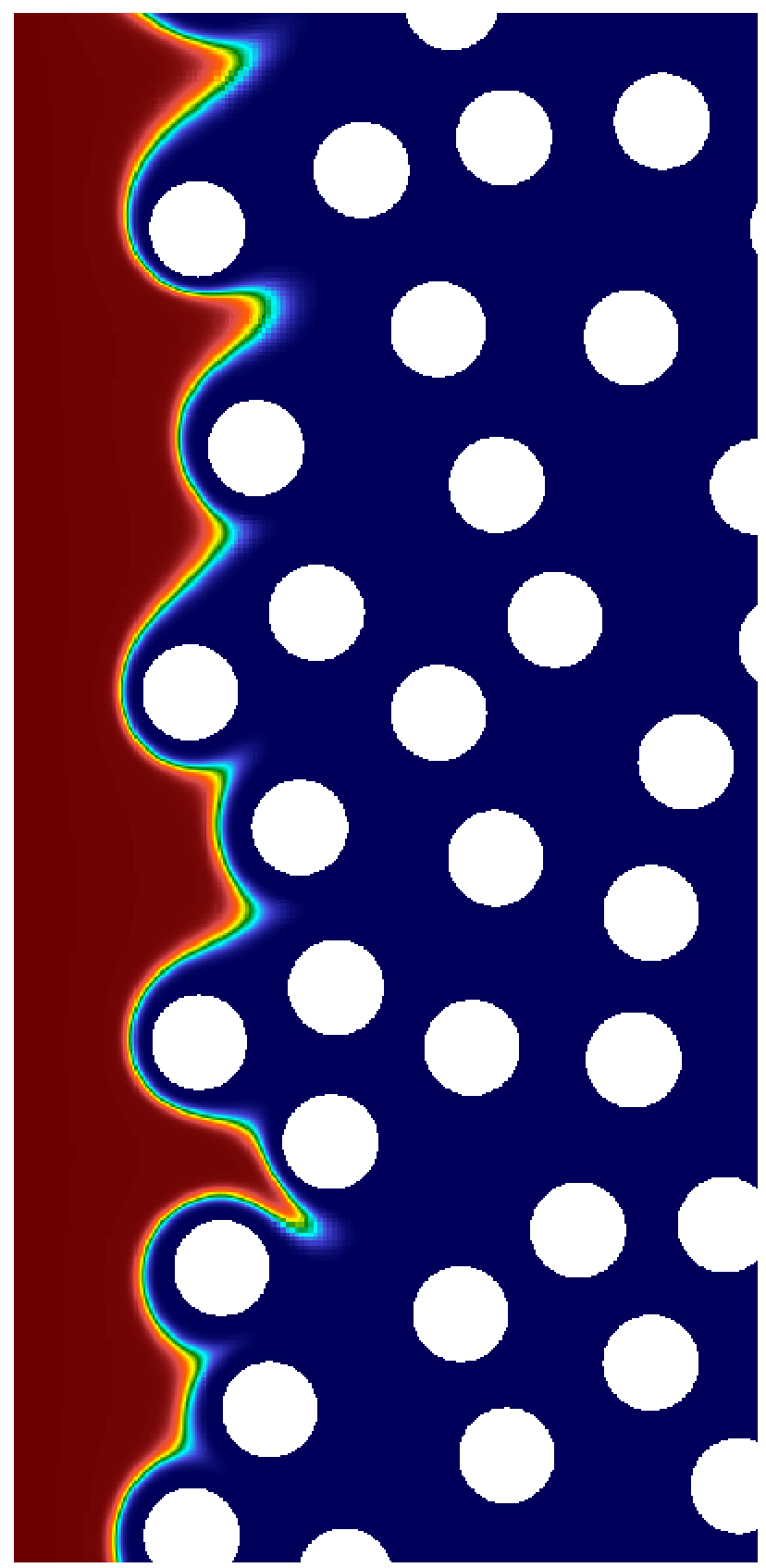}
\includegraphics[width=0.23\textwidth,height=0.22\textheight,keepaspectratio]{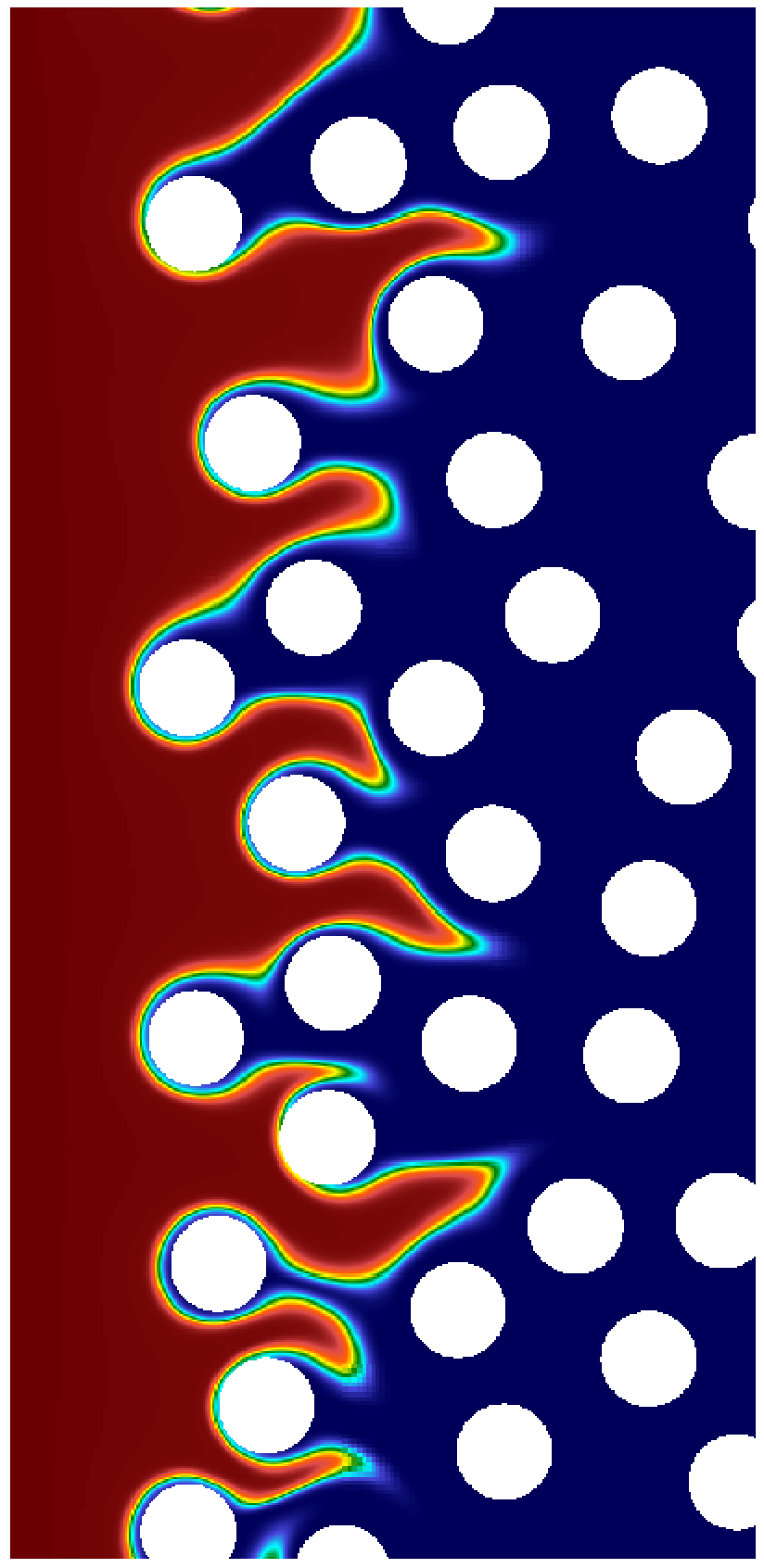}
\includegraphics[width=0.23\textwidth,height=0.22\textheight,keepaspectratio]{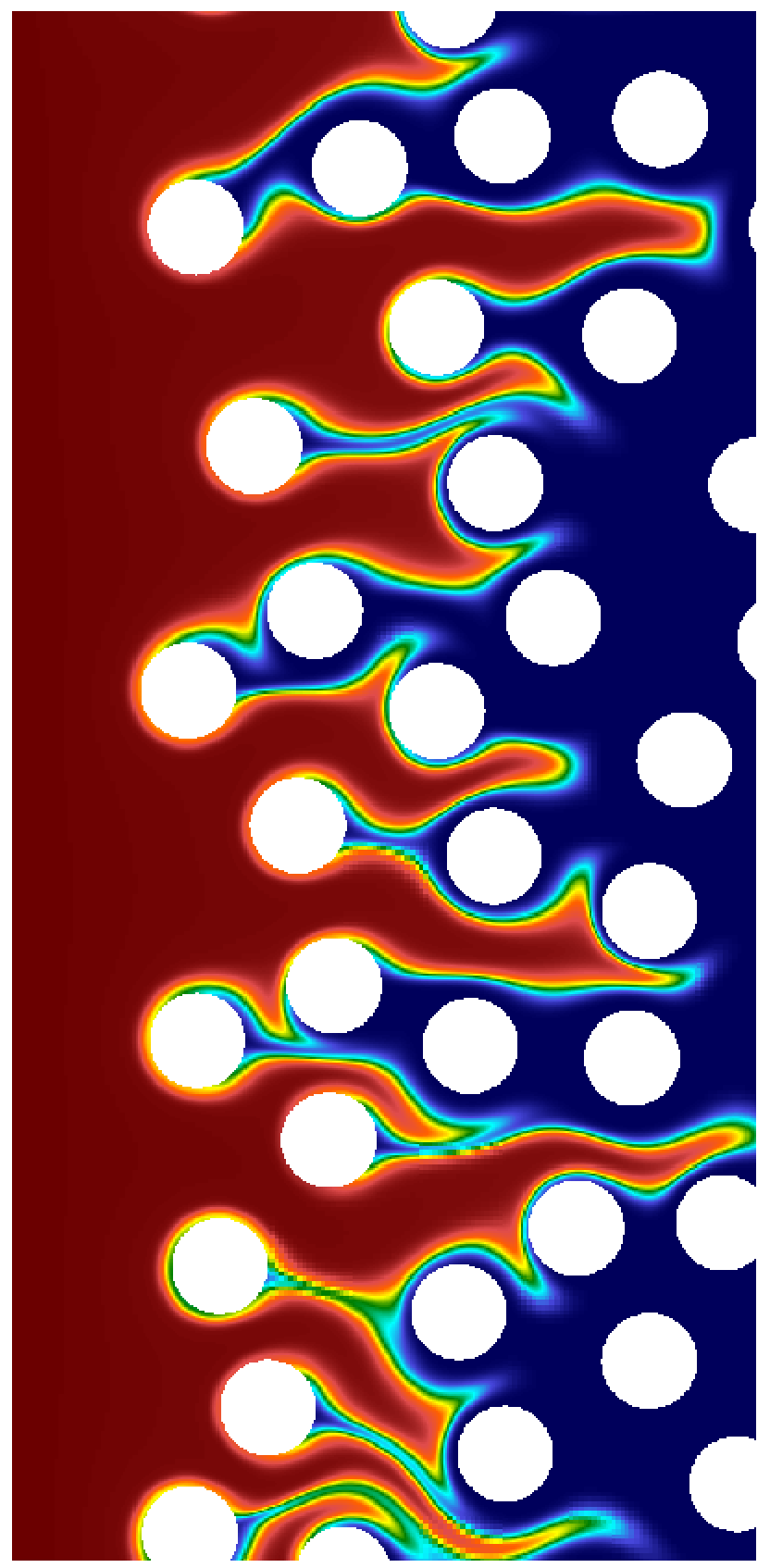}
\includegraphics[width=0.23\textwidth,height=0.22\textheight,keepaspectratio]{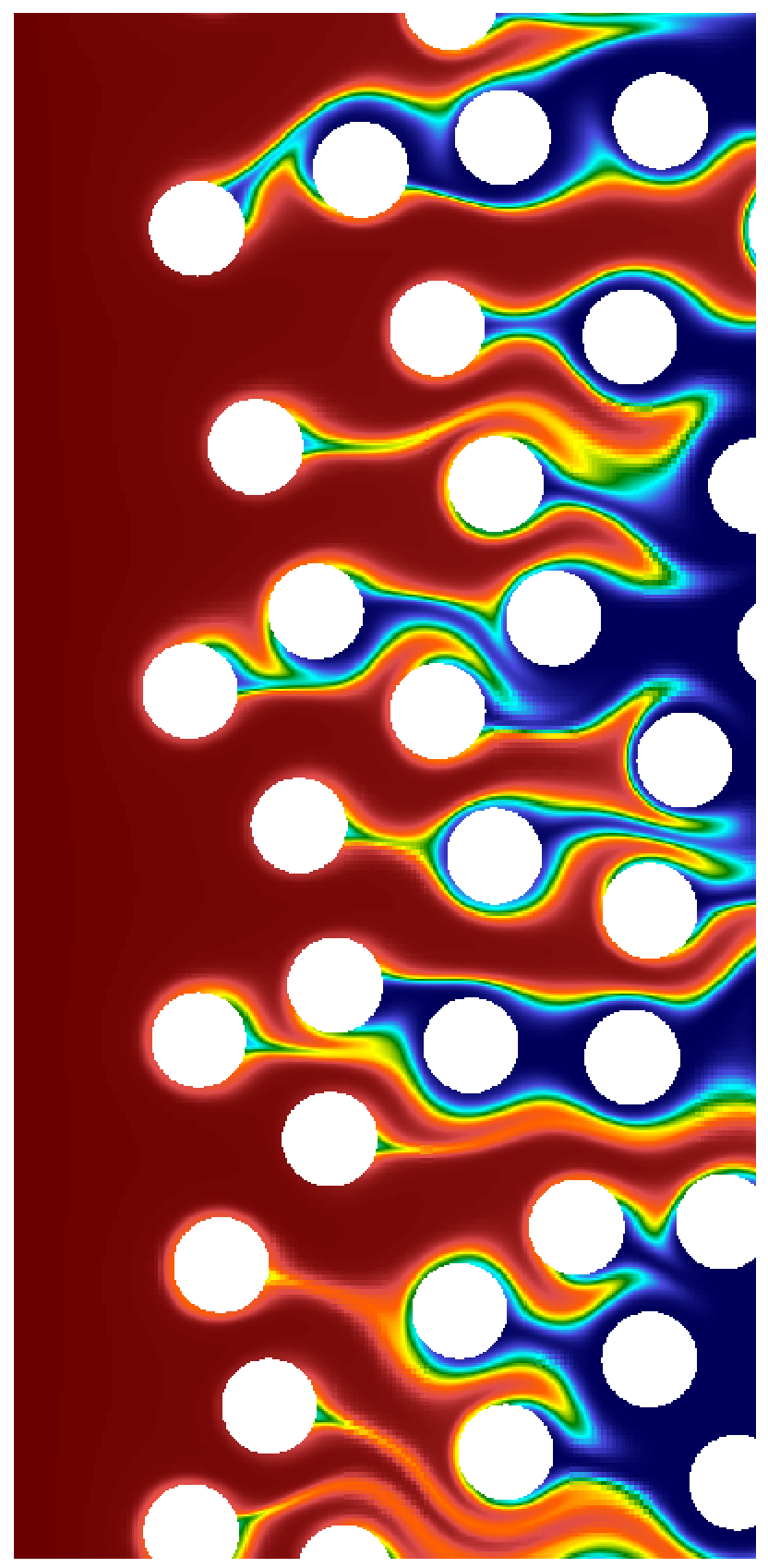}
\caption{Zoomed 2D adaptive ADR ($\lambda = 0.05~\text{s}^{-1}$) in a channel packed with 354 cylinders ($Re = 5$) at $t = 1.20, 1.39, 1.59, 1.81~\text{s}$.}
\label{fig::packedChannelamr}
\end{figure}

\begin{figure}[!htbp]
\centering
\includegraphics[width=0.23\textwidth,height=0.22\textheight,keepaspectratio]{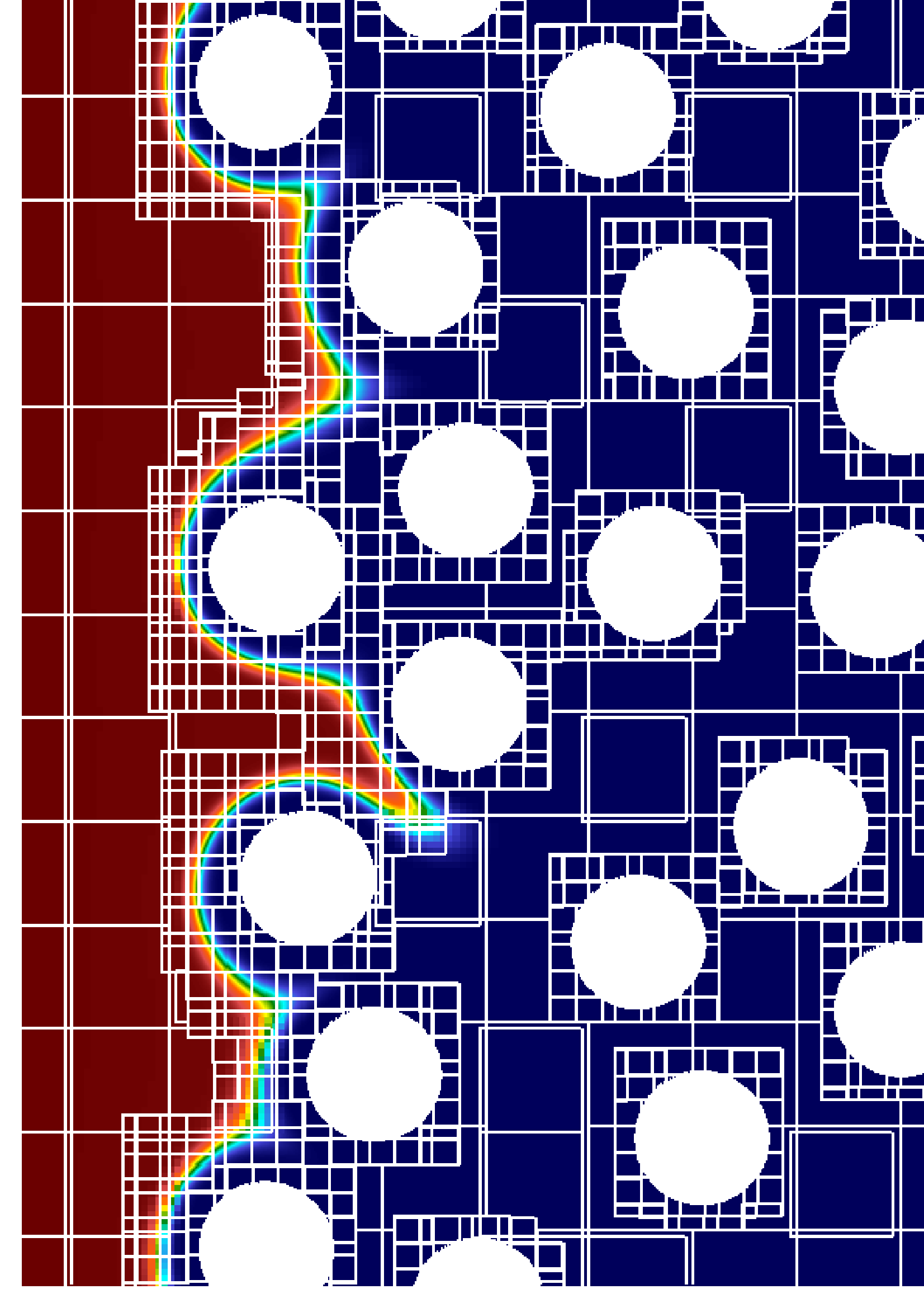}
\includegraphics[width=0.23\textwidth,height=0.22\textheight,keepaspectratio]{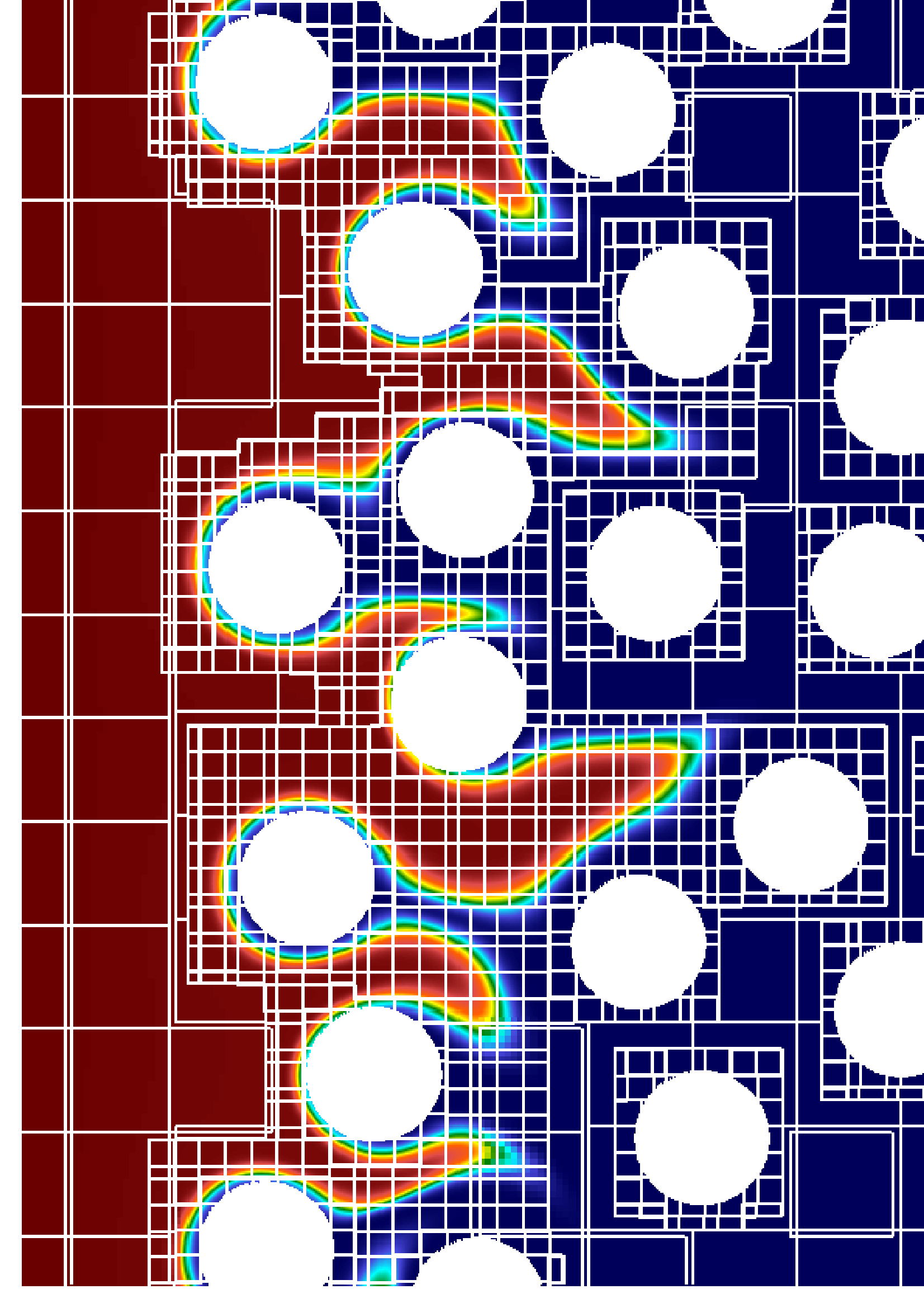}
\includegraphics[width=0.23\textwidth,height=0.22\textheight,keepaspectratio]{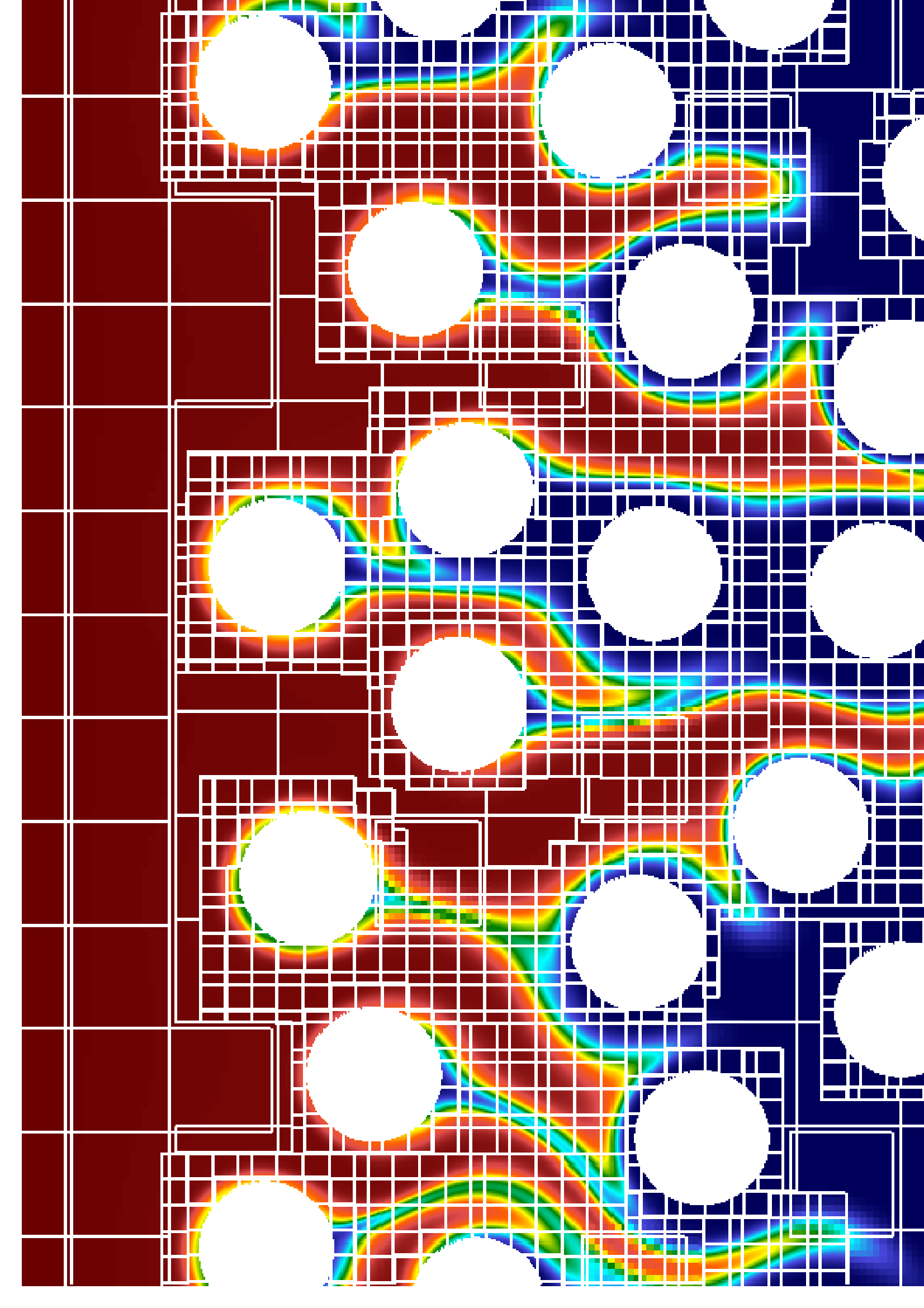}
\includegraphics[width=0.23\textwidth,height=0.22\textheight,keepaspectratio]{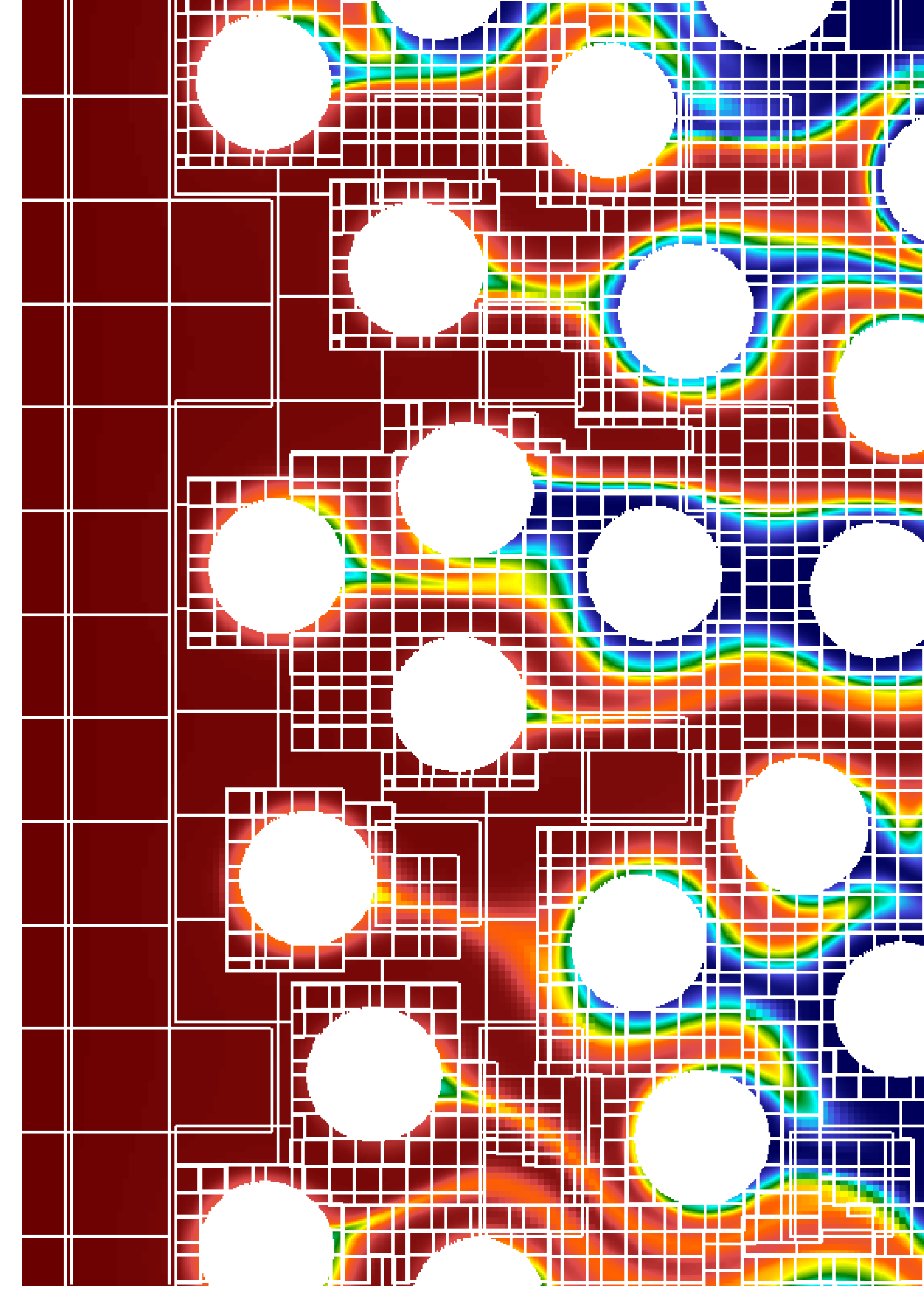}
\caption{AMR grid-block hierarchy corresponding to Figure~\ref{fig::packedChannelamr} ($16^2$ maximum block size).}
\label{fig::packedChannelamr_boxes}
\end{figure}

\begin{figure}[!htbp]
\centering
\includegraphics[width=0.92\textwidth,height=0.22\textheight,keepaspectratio]{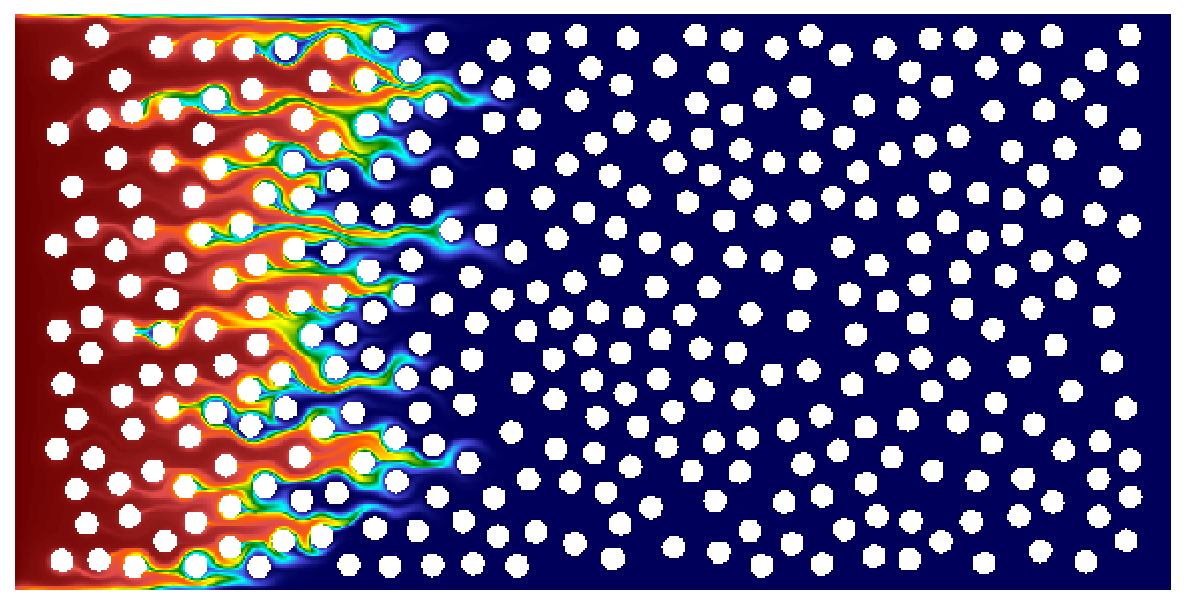}\\[4pt]
\includegraphics[width=0.92\textwidth,height=0.22\textheight,keepaspectratio]{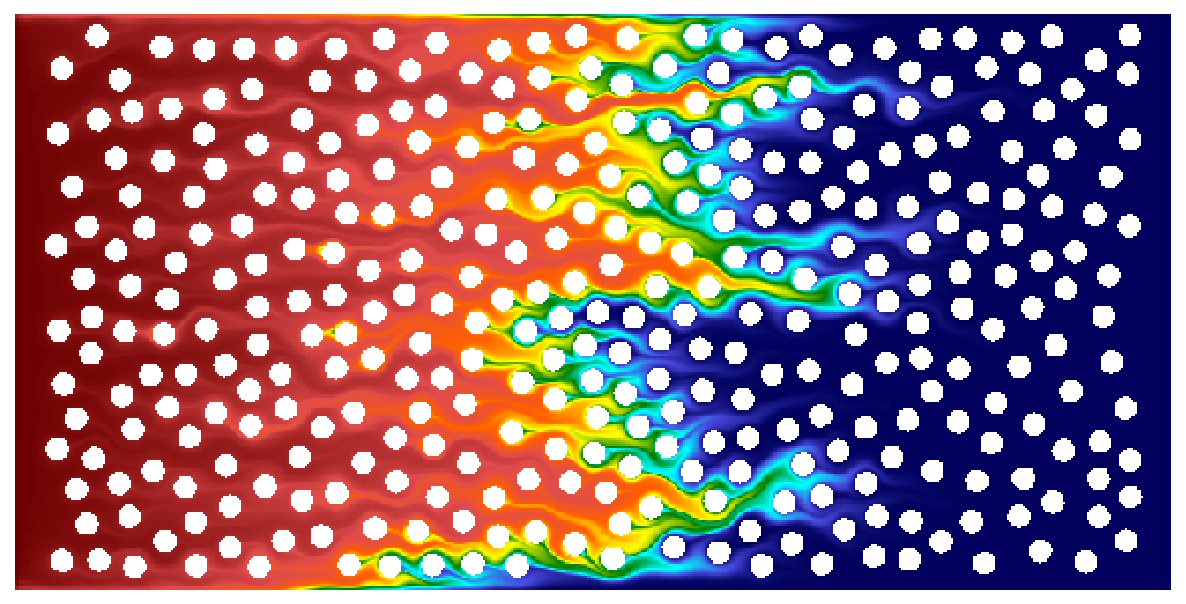}\\[4pt]
\includegraphics[width=0.92\textwidth,height=0.22\textheight,keepaspectratio]{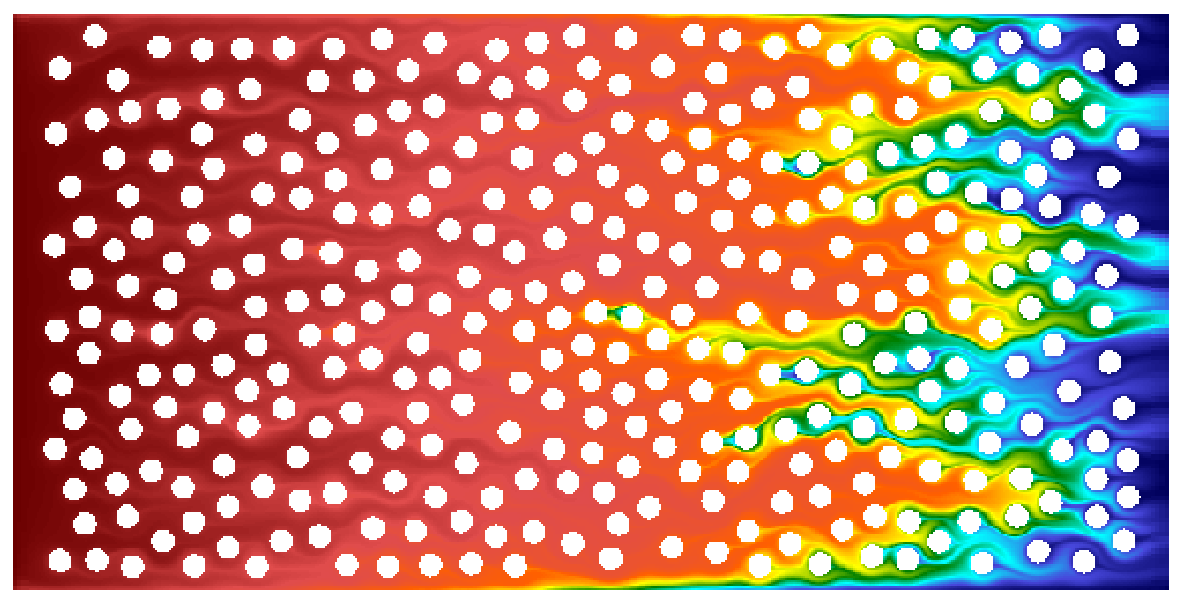}
\caption{Full-domain 2D ADR with $\lambda = 0.05~\text{s}^{-1}$ in the 354-cylinder channel at $t = 2.9, 5.1, 7.4~\text{s}$.}
\label{fig::packedChannel354_reacting_.05}
\end{figure}

\begin{figure}[!htbp]
\centering
\includegraphics[width=0.92\textwidth,height=0.22\textheight,keepaspectratio]{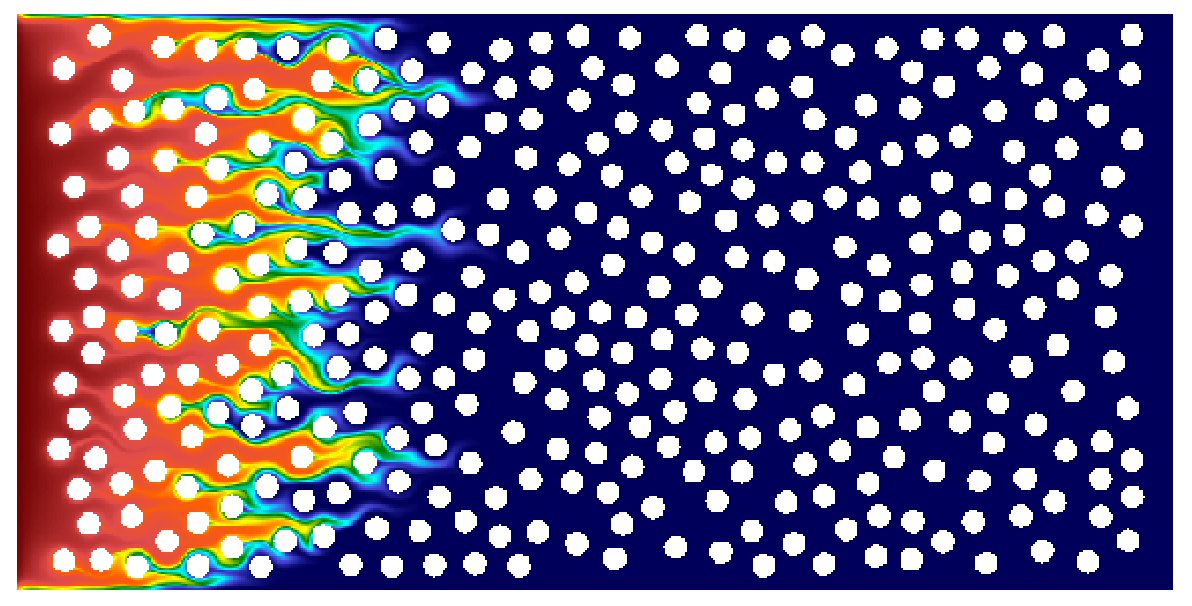}\\[4pt]
\includegraphics[width=0.92\textwidth,height=0.22\textheight,keepaspectratio]{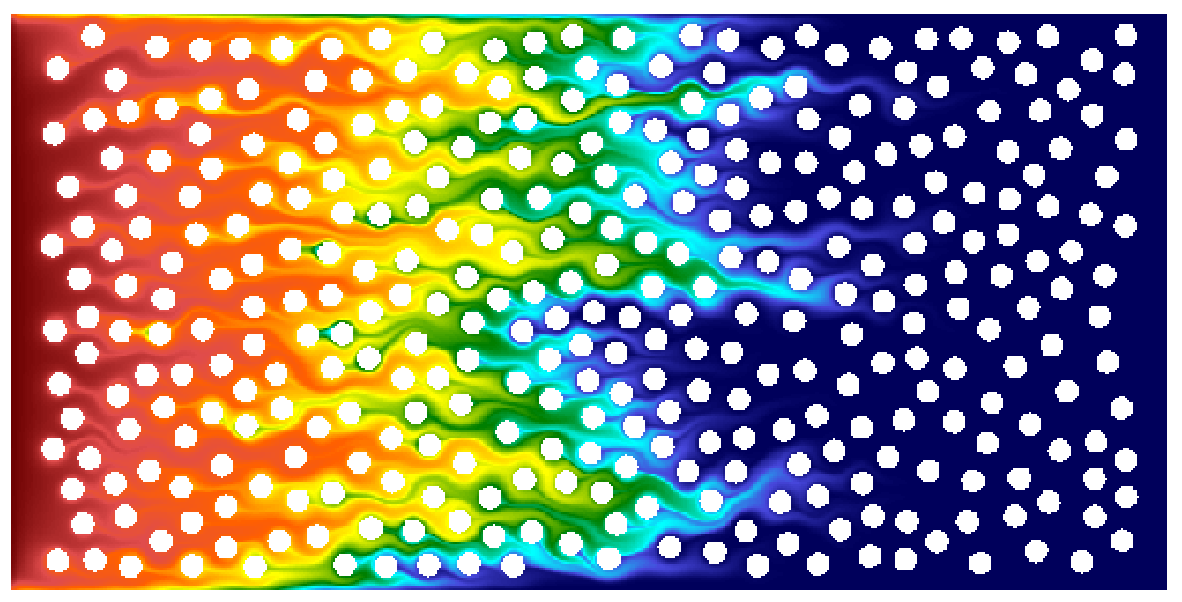}\\[4pt]
\includegraphics[width=0.92\textwidth,height=0.22\textheight,keepaspectratio]{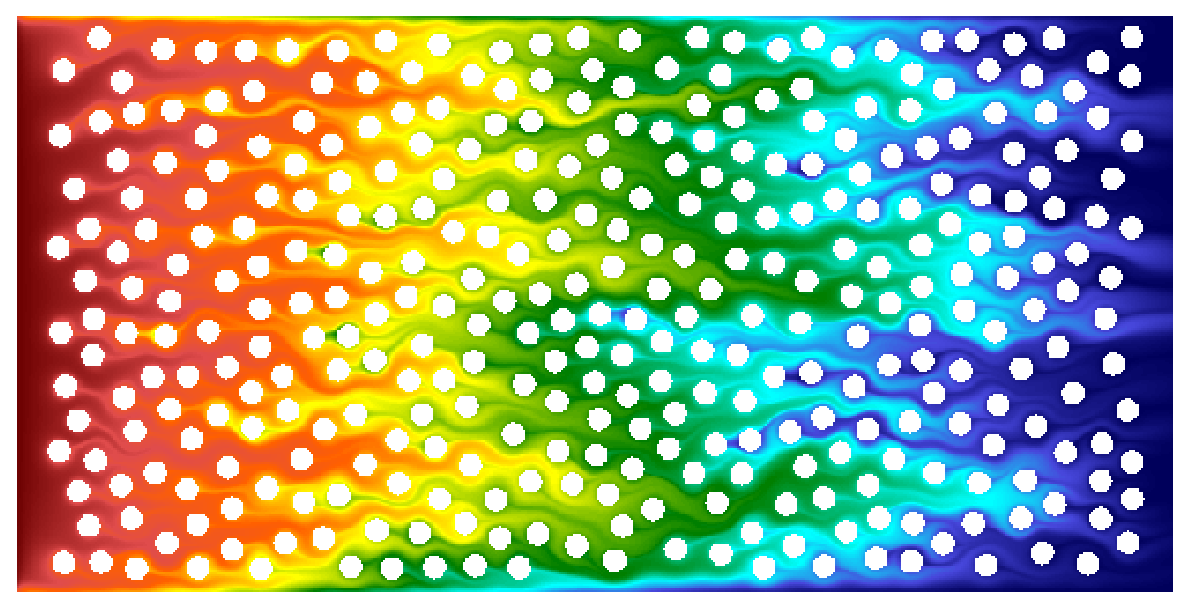}
\caption{Full-domain 2D ADR with $\lambda = 0.2~\text{s}^{-1}$ in the 354-cylinder channel at $t = 2.9, 5.1, 7.3~\text{s}$.}
\label{fig::packedChannel354_reacting_.2}
\end{figure}

We next apply dynamic two-level factor-4 AMR ($h_{\text{fine}} = 2~\mu\text{m}$, $16^2$ max block size) to a highly tortuous $1~\text{cm} \times 0.5~\text{cm}$ channel tightly packed with 354 cylinders of radius $100~\mu\text{m}$ at $Re = 5$, comparing decay constants $\lambda = 0.05~\text{s}^{-1}$ and $\lambda = 0.2~\text{s}^{-1}$ over $t \in [1.2, 7.4]~\text{s}$ (Figures~\ref{fig::packedChannelamr}--\ref{fig::packedChannel354_reacting_.2}). As the scalar plume enters the array, fine AMR blocks are generated automatically along the steep leading fingers threading narrow pore throats and are derefined upstream once the front passes and local concentration gradients relax. For $\lambda = 0.2~\text{s}^{-1}$, the high-concentration core ($c \approx 1$) reaches a maximum penetration distance by $t \approx 5.1~\text{s}$ and halts, while a diffuse reacted tail continues to spread slightly downstream by $t = 7.3~\text{s}$.

\subsubsection{\texorpdfstring{3D Flow and Reactive Transport in a Sphere-Packed Column ($Re = 0.5$)}{3D Flow and Reactive Transport in a Sphere-Packed Column (Re = 0.5)}}

\begin{figure}[!htbp]
\centering
\includegraphics[width=0.72\textwidth,height=0.22\textheight,keepaspectratio]{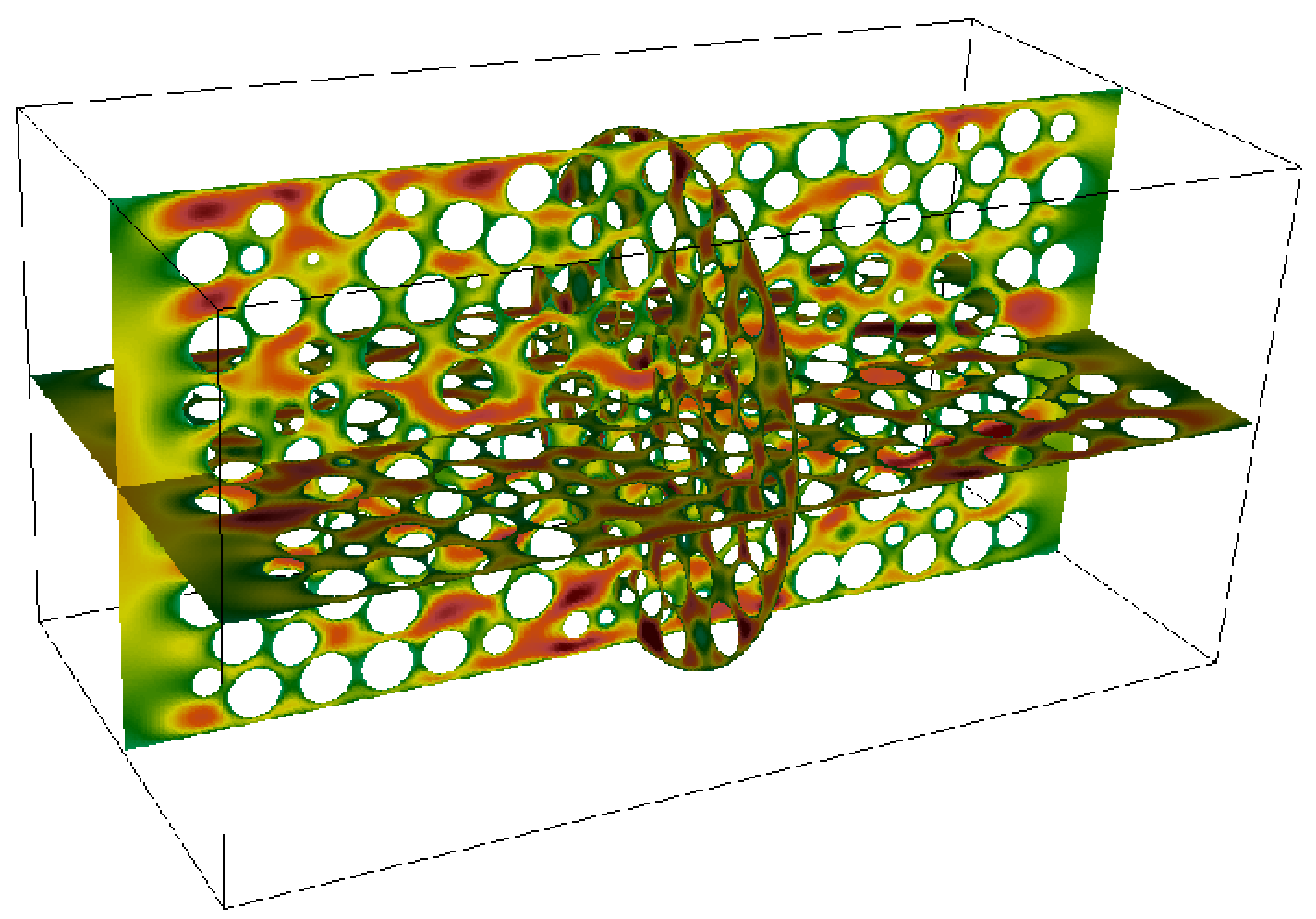}\\[4pt]
\includegraphics[width=0.72\textwidth,height=0.22\textheight,keepaspectratio]{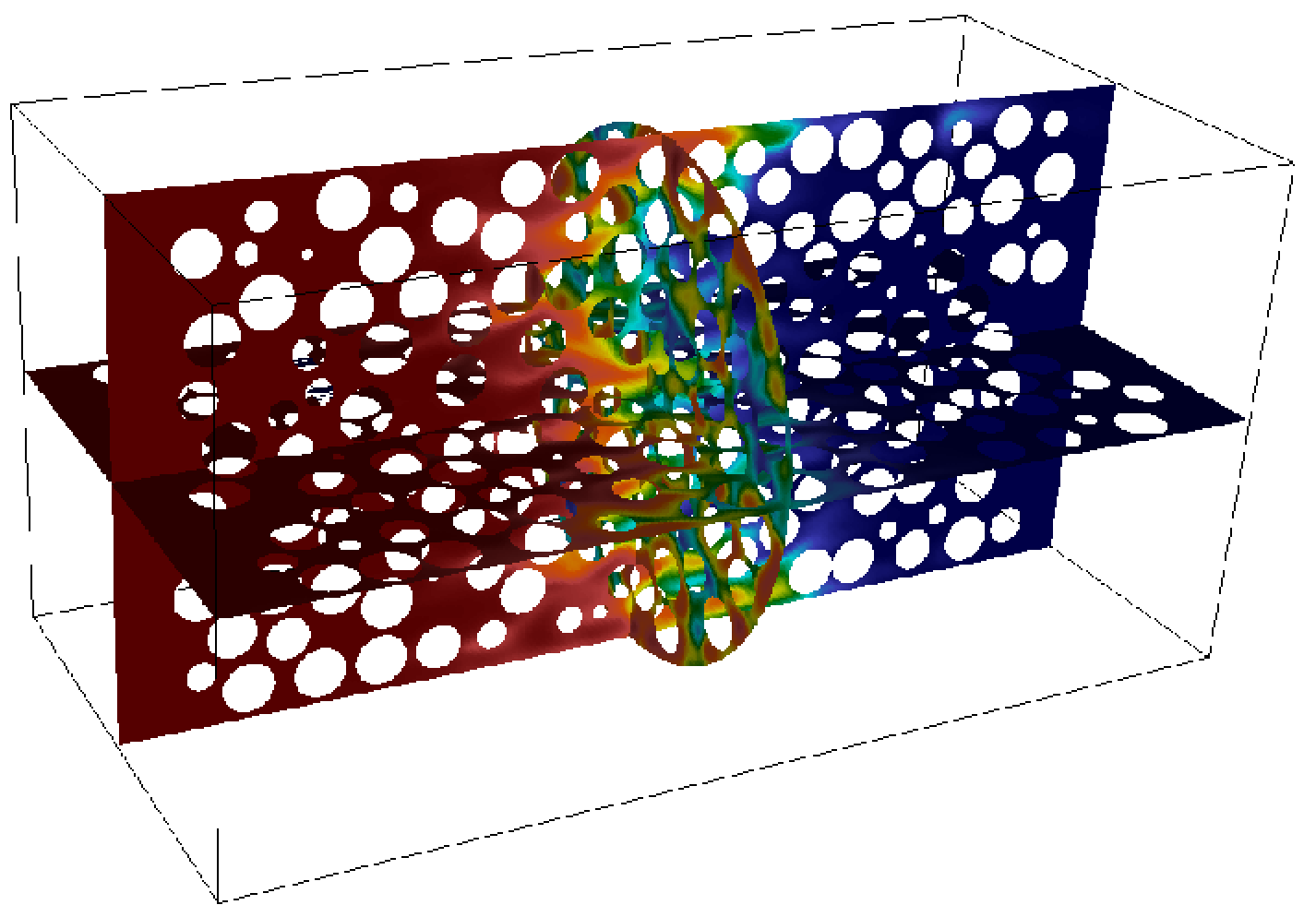}\\[4pt]
\includegraphics[width=0.72\textwidth,height=0.22\textheight,keepaspectratio]{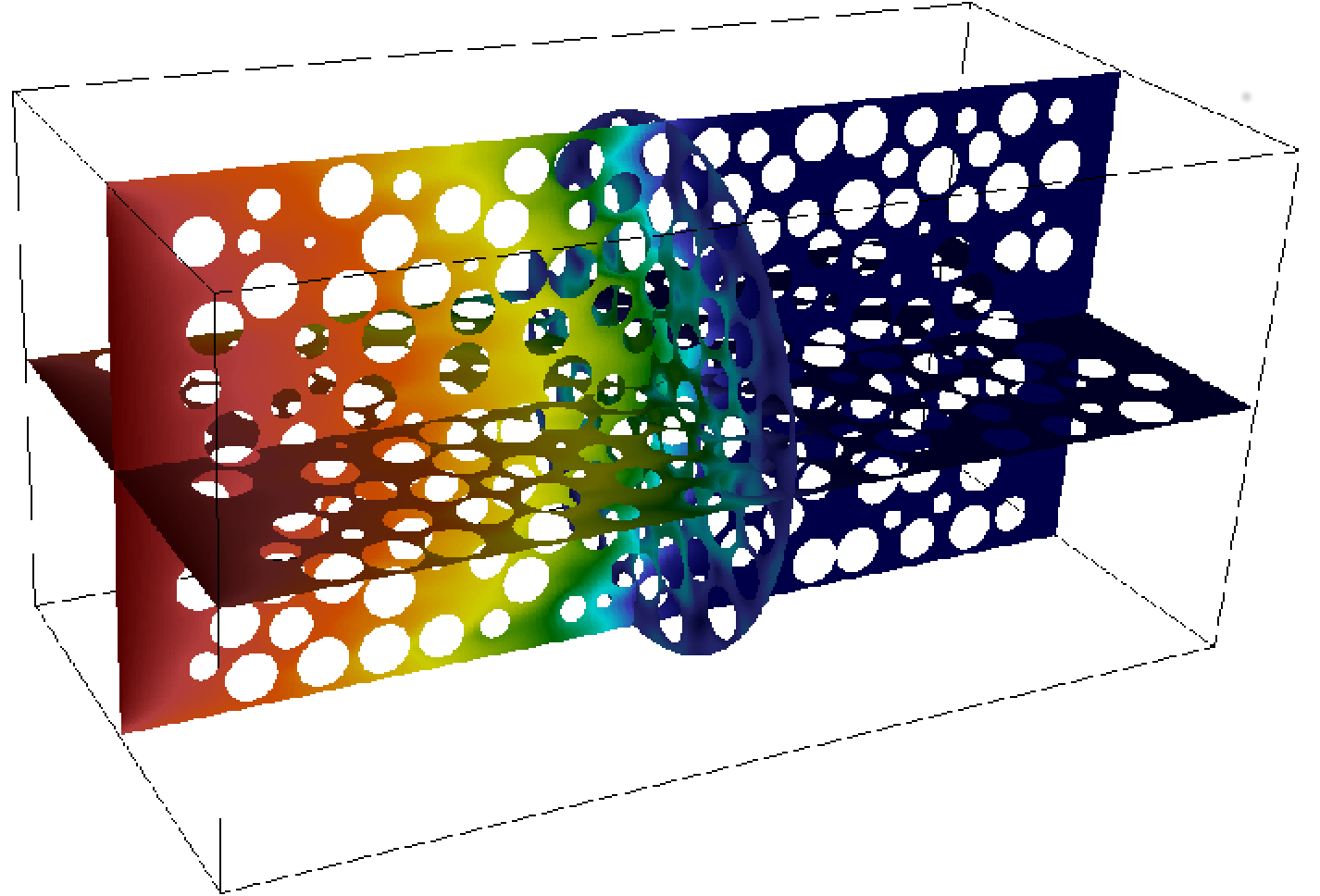}
\caption{3D flow and scalar transport in a 1,500-sphere packed column ($Re = 0.5$, $h \approx 20~\mu\text{m}$): steady-state velocity (top), advection-diffusion at $t = 32~\text{s}$ (middle), and ADR with $\lambda = 0.025~\text{s}^{-1}$ at $t = 32~\text{s}$ (bottom).}
\label{fig::3DADR}
\end{figure}

Building on the 2D AMR front-tracking benchmarks, we next demonstrate 3D coupled Navier--Stokes flow and scalar transport in a $1~\text{cm}$ long, $0.5~\text{cm}$ diameter cylindrical column packed with 1,500 spheres of radius $250~\mu\text{m}$ at grid resolution $h \approx 20~\mu\text{m}$ and inlet Reynolds number $Re = 0.5$ (Figure~\ref{fig::3DADR}). Comparing 3D steady-state pore velocity against transient advection-diffusion and reacting ADR ($\lambda = 0.025~\text{s}^{-1}$) at $t = 32~\text{s}$, the 3D simulations reveal strong three-dimensional preferential flow paths and tortuous pore-scale fingering. Consistent with the 2D packed arrays, reaction kinetics arrest the forward advance of the high-concentration plume and broaden the active reaction zone across roughly half the column length, reaching a stationary reactive front without $L^\infty$ bound violations across all 3D cut cells.

\subsubsection{3D Pore-Scale Transport Across Single- and Multi-Porosity Zones}
\label{sec::slide18_3d_porosity}

\begin{figure}[!htbp]
\centering
\includegraphics[width=\textwidth]{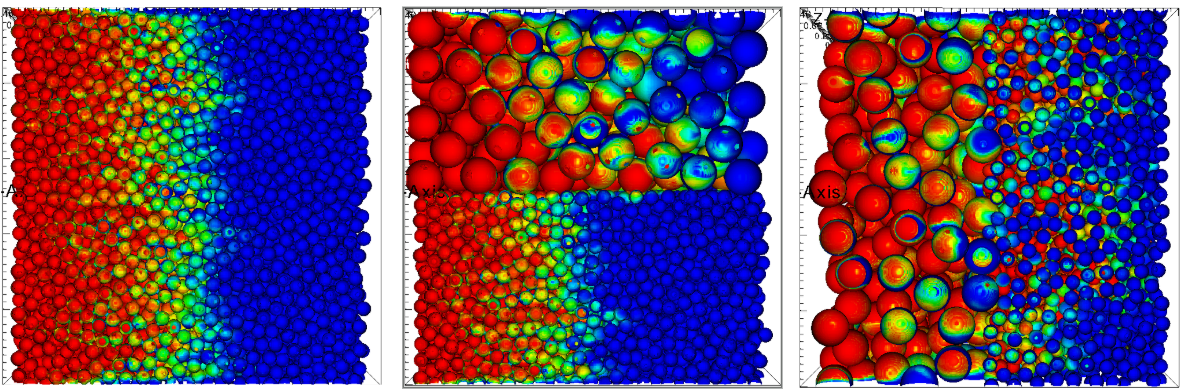}
\caption{Horizontal comparison of the three 3D pore-scale transport configurations for varying porosity and agglomeration.}
\label{fig::slide18_variable_porosity}
\end{figure}

To bridge uniform-packing benchmarks, we also note the three-dimensional pore-scale transport configurations (\emph{3D pore scale simulations}) Figure~\ref{fig::slide18_variable_porosity}), which contrast scalar transport in a single-porosity zone (40\% porosity) against multi-porosity zones combining 40\% and 80\% porosity regions. In contrast to the homogeneous 1,500-sphere column above, zoned 40\%/80\% representations capture contrasts between tighter aggregate domains and more open macroporous pathways while explicitly resolving packed sphere surface area using the embedded boundary finite volume formulation.

\subsubsection{Transient Channel-to-Matrix Invasion in a Nanoporous Microreactor}

\begin{figure}[!htbp]
\centering
\includegraphics[width=0.95\textwidth,height=0.22\textheight,keepaspectratio]{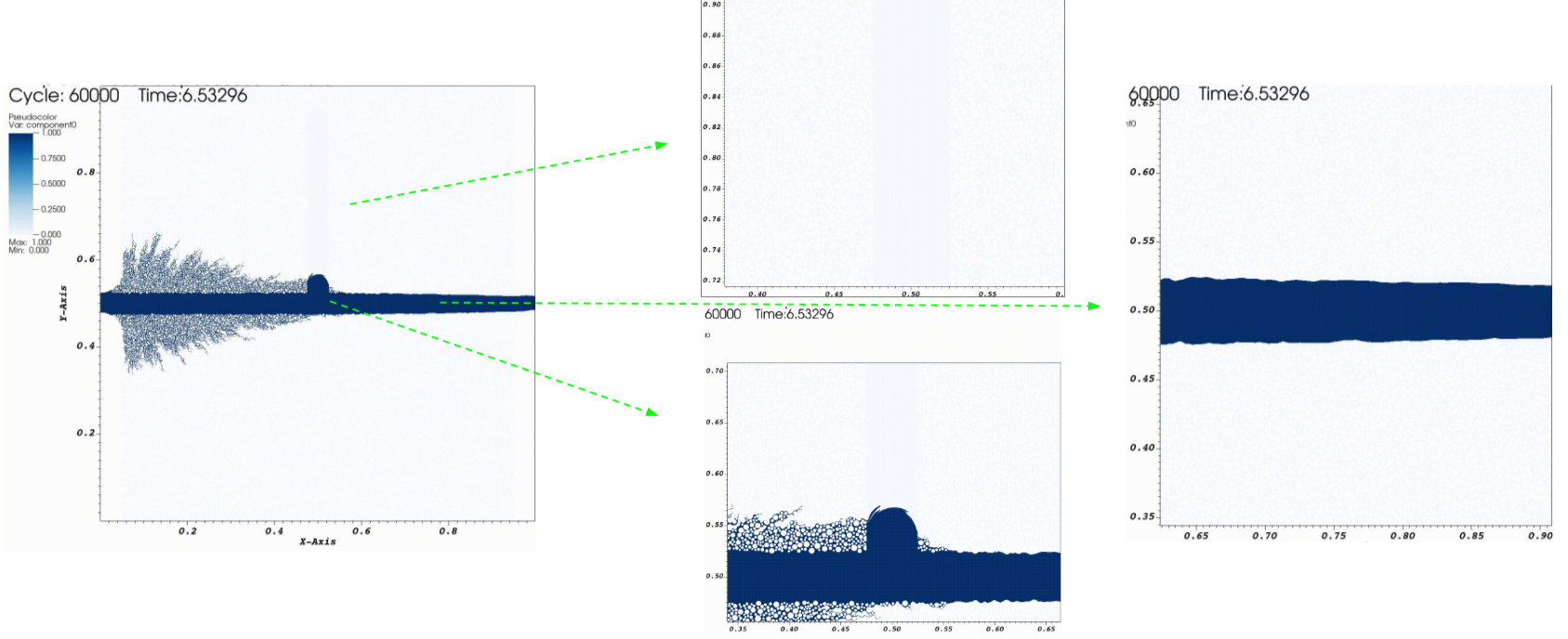}\\[4pt]
\includegraphics[width=0.95\textwidth,height=0.22\textheight,keepaspectratio]{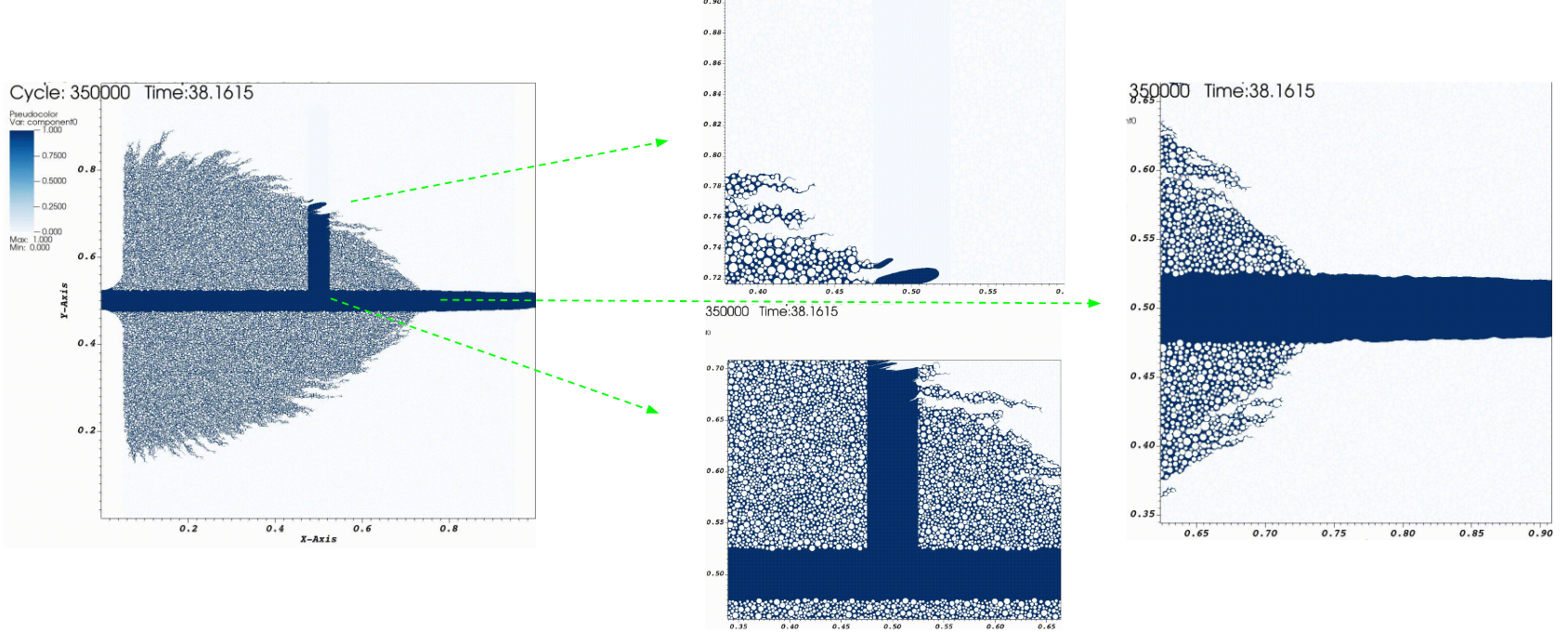}\\[4pt]
\includegraphics[width=0.95\textwidth,height=0.22\textheight,keepaspectratio]{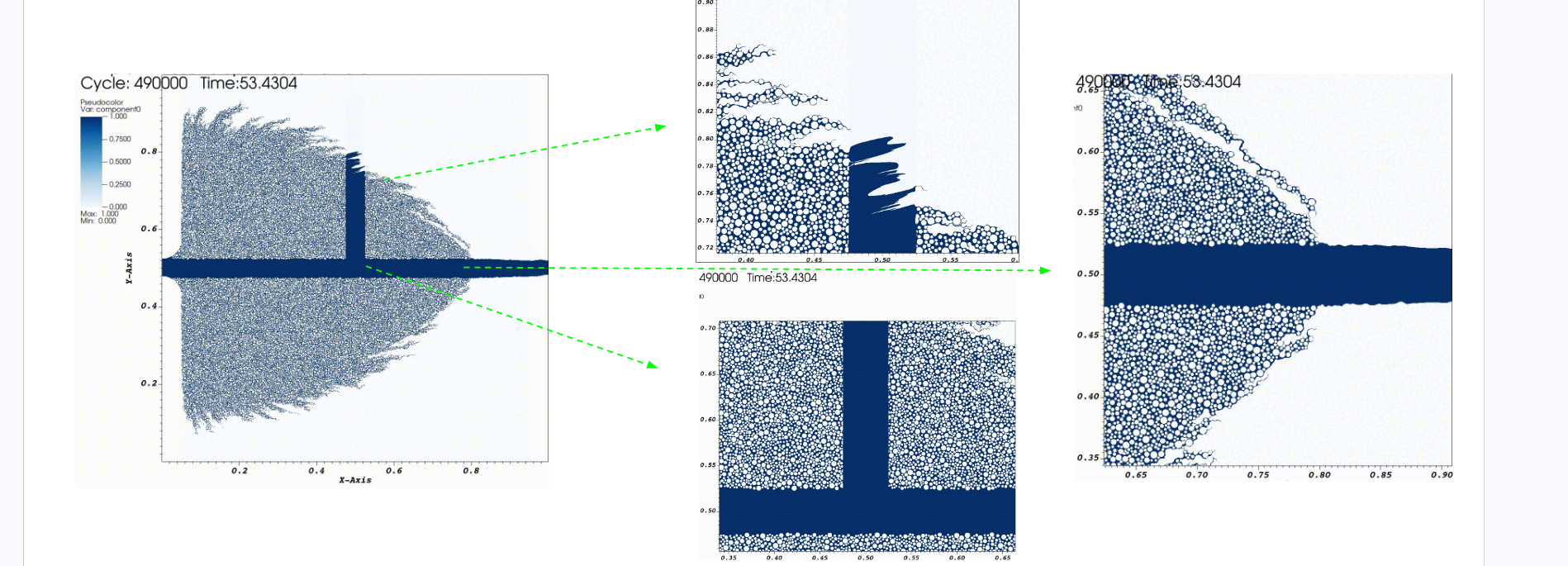}
\caption{Evolution of scalar/phase-field invasion ($c \in [0,1]$, flow rate comparable to $200~\mu\text{L/min}$) in a nanoporous microreactor with magnified views of the transverse junction and downstream channel: top, $t = 6.53296~\text{s}$ (cycle $60{,}000$); middle, $t = 38.1615~\text{s}$ (cycle $350{,}000$); bottom, $t = 53.4304~\text{s}$ (cycle $490{,}000$).}
\label{fig::microreactor_invasion}
\end{figure}

To complement the 3D simulations above, we also examine transient scalar/phase-field invasion ($c \in [0,1]$) in a highly heteregeneous nanoporous microreactor at a flow rate comparable to $200~\mu\text{L/min}$ (Figure~\ref{fig::microreactor_invasion}). Across $t = 6.53~\text{s}$ (cycle $60{,}000$), $t = 38.16~\text{s}$ (cycle $350{,}000$), and $t = 53.43~\text{s}$ (cycle $490{,}000$), preferential advection first saturates the central channel before driving asymmetric fingering into the flanking porous matrix and transverse branch. Note that this benchmark represents a planar cross-sectional configuration rather than the 3D sphere-pack column itself, and is included here to illustrate multiscale interface-to-matrix transport coupling across pore-throat junctions.

\section{Conclusions}
\label{sec::conclusion}

We have presented an adaptive, conservative, second-order accurate embedded boundary finite volume algorithm for solving the 2D and 3D incompressible Navier--Stokes equations coupled with scalar advection-diffusion-reaction transport in complex heterogeneous geometries. By formulating both the Crank--Nicolson viscous momentum predictor and the Crank--Nicolson diffusive scalar update in volume-weighted cut-cell form ($\kappa \mathcal{L}\varphi = \kappa f$), the method eliminates the small-cell stability constraint without cell merging or geometric alteration. In addition, we introduced a conservative mass-weighted cut-cell scalar redistribution scheme in which the cut-cell volume fraction cancels analytically from the update denominator, ensuring strict $L^\infty$-norm preservation ($c \in [0,1]$) across arbitrarily small irregular control volumes.

Combined with dynamic block-structured AMR and GPU-accelerated parallel algebraic multigrid (EB-AMG) solvers using a special PETSc-hypre interface in the Chombo framework \cite{CiSE2014,Trebotich:2024}, this algorithm provides a production-scale tool for resolving pore-scale geochemical reactive transport beyond traditional continuum REV sizes \cite{molinsETAL:2012,molinsETAL:2014} as well as heat transport in geothermal fracture networks. The approach extends to engineering applications where explicit resolution of surface topology is needed to discern heat transfer coefficients in high heat flux laser-engineered materials for cooling as well as engineering-scale concentration polarization in confined membrane devices \cite{Trebotich:2024}. Furthermore, because the cut-cell finite volume operators are directly compatible with space-time moving embedded boundaries and sharp-interface two-phase solvers \cite{Miller-Trebotich:2012,TrebotichETAL:2024,Miller-Trebotich:2026}, this methodology provides a consistent foundation for modeling multiphase reactive transport with evolving mineral pore geometries \cite{molins2017mineralogical}.

\section*{Acknowledgments}
This material is based upon work supported by the U.S. Department of Energy, Office of Science, Office of Advanced Scientific Computing Research, and in part by the Office of Basic Energy Sciences Energy Frontier Research Centers, the DOE Exascale Computing Project, and the DOE Earthshot Initiative and used resources of the National Energy Research Scientific Computing Center (NERSC), all under Contract No. DE-AC02-05CH11231. This research also used resources of the Oak Ridge Leadership Computing Facility at the Oak Ridge National Laboratory, supported by the Office of Science of the U.S. Department of Energy under Contract No. DE-AC05-00OR22725.

\end{document}